\documentclass[aos,preprint,noinfoline]{imsart}

\makeatletter

\let\info@line\@empty

\def\printaddresses{}

\def\address{\@ifnextchar[{\address@fmt}{\address@fmt[]}}
\def\address@fmt[#1]#2{%
  \smart@par%
  \let\author@fmt@init\author@fmt@init@def
  \vskip\address@skip%
  {\address@style\address@size\leavevmode
   \ifx.#1.\else
     \usethankscounter{addressref}\thanksmark{#1}\restorethankscounter
   \fi
   #2\par}}

\makeatother

\makeatletter
\renewcommand\normalsize{%
    \@setfontsize\normalsize{12pt}{12pt}%
    \abovedisplayskip 7pt plus 3pt minus 3pt%
    \belowdisplayskip \abovedisplayskip
    \abovedisplayshortskip \abovedisplayskip
    \belowdisplayshortskip \abovedisplayskip
    \let\@listi\@listI
}
\renewcommand\small{%
    \@setfontsize\small{11pt}{11pt}%
    \abovedisplayskip 6pt plus 2pt minus 2pt%
    \belowdisplayskip \abovedisplayskip
    \abovedisplayshortskip \abovedisplayskip
    \belowdisplayshortskip \abovedisplayskip
}
\renewcommand\footnotesize{%
    \@setfontsize\footnotesize{10pt}{10pt}%
    \abovedisplayskip 6pt plus 2pt minus 2pt%
    \belowdisplayskip \abovedisplayskip
    \abovedisplayshortskip \abovedisplayskip
    \belowdisplayshortskip \abovedisplayskip
}
\normalsize
\makeatother

\usepackage{float,graphicx,amsmath,bbold,multirow,booktabs,threeparttable,multirow,footmisc,amsthm,diagbox,longtable,mathrsfs,upgreek,adjustbox,rotating,colortbl,bm,soul}

\usepackage{ulem}

\usepackage[authoryear,comma,sort&compress]{natbib}

\usepackage[table]{xcolor}
\usepackage[title]{appendix}
\usepackage[graphicx]{realboxes}
\allowdisplaybreaks[4]

\startlocaldefs
\newtheorem{remark}{\textbf{Remark}}
\newtheorem{theorem}{\textbf{Theorem}}[section]

\newtheorem{assumption}{\textbf{Assumption}}%[section]

\numberwithin{equation}{section}
\endlocaldefs

\usepackage{xr}
\usepackage[colorlinks,linkcolor=blue,anchorcolor=blue,citecolor=blue]{hyperref}

\usepackage[left=1in, right=1in, top=1.3in, bottom=1.3in]{geometry}

\begin{document}

\begin{frontmatter}
\title{On a Semi-homogeneous Panel Vector Autoregressive Model}\thankstext{t1}{Address correspondence to Ke Zhu: The University of Hong Kong, Hong Kong. E-mail: mazhuke@hku.hk}
\thankstext{t2}{Codes and data are publicly available at \url{https://github.com/zihaopu/Semi_Homo_PVAR}.}
\runtitle{}

%: Semi-homogeneous Panel Vector Autoregressive Model: Inference and Application

\begin{aug}
%%%%%%%%%%%%%%%%%%%%%%%%%%%%%%%%%%%%%%%%%%%%%%%
%% Only one address is permitted per author. %%
%% Only division, organization and e-mail is %%
%% included in the address.                  %%
%% Additional information such as            %%
%% identifying the corresponding author must %%
%% be included in in the Acknowledgments     %%
%% section if necessary.                     %%
\author{\fnms{Zihao}~\snm{Pu}\ead[label=e1]{zihaopu@connect.hku.hk}},
\author{\fnms{Bing}~\snm{Su}\ead[label=e2]{subing@connect.hku.hk}},
\author{\fnms{Ke}~\snm{Zhu}\ead[label=e3]{mazhuke@hku.hk}}
%%%%%%%%%%%%%%%%%%%%%%%%%%%%%%%%%%%%%%%%%%%%%%
%% Addresses                                %%
%%%%%%%%%%%%%%%%%%%%%%%%%%%%%%%%%%%%%%%%%%%%%%
% \address{Department of Statistics and Actuarial Science, School of Computing and Data Science, The University of Hong Kong}

\affiliation{Department of Statistics and Actuarial Science, The University of Hong Kong}
\end{aug}

\begin{abstract}
Large panel vector data often exhibit common economic relationships alongside heterogeneity in their strength and direction. To capture this coexistence of commonality and heterogeneity, we propose a new semi-homogeneous panel vector autoregressive (PVAR) model in which each unit's slope coefficient matrix is the product of a homogeneous matrix and a heterogeneous exposure parameter. For this model, we develop a two-step least squares (LS) procedure to estimate heterogeneous exposure parameters and the homogeneous matrix step-wisely. Under certain conditions allowing the cross-sectional and serial dimensions to diverge at the same rate, we establish consistency and asymptotic normality of the proposed LS estimators and develop a bias correction method for the LS estimator of the homogeneous matrix. Moreover, we construct a pooling test for exposure heterogeneity and derive its limiting distributions under the null and local alternative. Empirically, we demonstrate the satisfactory finite-sample performance of the proposed LS estimators, bias correction method, and pooling test under different disturbance specifications via simulations. As two applications, using the semi-homogeneous PVAR model, we identify a common momentum mechanism in housing market data and a common reversal mechanism in retail data, with heterogeneous exposures across countries and product categories, respectively.
\end{abstract}


\end{frontmatter}
%%%%%%%%%%%%%%%%%%%%%%%%%%%%%%%%%%%%%%%%%%%%%%
%% Please use \tableofcontents for articles %%
%% with 50 pages and more                   %%
%%%%%%%%%%%%%%%%%%%%%%%%%%%%%%%%%%%%%%%%%%%%%%
%\tableofcontents

%%%%%%%%%%%%%%%%%%%%%%%%%%%%%%%%%%%%%%%%%%%%%%
%%%% Main text entry area:

% \newpage

\doublespacing
% equaltion below
\setlength{\abovedisplayskip}{6pt plus 2pt minus 2pt}
\setlength{\belowdisplayskip}{6pt plus 2pt minus 2pt}
\setlength{\abovedisplayshortskip}{4pt plus 1pt minus 1pt}
\setlength{\belowdisplayshortskip}{4pt plus 1pt minus 1pt}

\section{Introduction}
Economic units are often governed by a common underlying mechanism, while differing in their exposure or sensitivity to that mechanism. Taking the housing market as an example, \citet{englund1997house} document substantial similarities in house price dynamics across different countries. They further show that house price growth is related to both its own past movements and economic indicators such as gross domestic product growth. Besides its past values and certain economic indicators, house price could broadly also have a common relationship with rent price, as both are driven by similar economic fundamentals and their co-movements are anticipated by market participants (\citealp{poterba1984tax}; \citealp{saiz2007immigration}). However, different economic units are likely to be exposed to the aforementioned common mechanisms with varying intensities, which are caused by variations in factors such as elastic housing supply; see, for example,  \cite{Saiz2010} and \cite{hilber2026rise}. Thus, although there are common mechanisms governing the dynamics of house prices and rent prices (as well as their responses to economic and demographic conditions), the intensity and potentially the direction of exposure to these common mechanisms are apt to vary across units.

The phenomenon above in the housing market, characterized by both commonality and heterogeneity of multivariate endogenous variables, could also frequently appear in other cross-sectional contexts; see, for example, the study of relative growth in financial development (\citealp{RajanZingales1998}) and the collateral mechanism in firm investment (\citealp{bahaj2020home}). Hence, it calls for a panel data model to capture the co-existence of commonality and heterogeneity across all units. However, conventional panel data models typically specify slope coefficients as either fully homogeneous, fully heterogeneous, or homogeneous within latent groups, rendering them inadequate for this purpose. Specifically, fully homogeneous models assume that all units share identical slope coefficients (\citealp{arellano1991some}), thereby capturing only commonality. In contrast, fully heterogeneous models permit each unit to have its own unrestricted slope coefficients (\citealp{pesaran1995estimating}; \citealp{cao2024oracle}), thus capturing only heterogeneity. Latent-group models, on the other hand, assume that units within the same group share identical slope coefficients, while these coefficients differ across groups (\citealp{lin2012estimation}; \citealp{su2016identifying}; \citealp{wang2018homogeneity}). Consequently, latent-group models only achieve commonality within a group and heterogeneity across groups.

In this paper, we are motivated to propose a novel semi-homogeneous panel vector autoregressive (PVAR) model:
\begin{align} \label{eq: main model}
    Y_{it} = C_i+ b_i D W_{it} + U_{it},
\end{align}
for $i=1,\dots,N$ and $t=1,\dots,T$, where
\begin{align*}
    D = (A,G)\in  \mathcal{R}^{m\times (m+p)},\quad
    W_{it} = (Y_{i,t-1}',X_{it}')' \in  \mathcal{R}^{m+p}.
\end{align*}
Here, $Y_{it} \in \mathcal{R}^{m}$ is a vector of endogenous variables for unit $i$ at time $t$, $X_{it} \in \mathcal{R}^{p}$ is a vector of exogenous variables, $C_i$ is the unobserved fixed effect, and $U_{it}$ is model disturbance. The homogeneous parameter matrix $D=(A,G)$ with $A\in\mathcal{R}^{m\times m}$ and $G\in\mathcal{R}^{m\times p}$ captures the shared common structural relationships among the variables, while the heterogeneous exposure parameter $b_i\in\mathcal{R}$ reflects the strength and direction of unit $i$'s exposure to this common mechanism. For identification, we fix the $(1,1)$-th entry of $D$ to one. Model (\ref{eq: main model}) has a linkage with some existing frameworks. When $m=1$ and all $b_i$ randomly center around a fixed point $b$ (i.e., $b_i=b+\eta_i$ with $E\eta_i=0$ and $E\eta_i^2=c$), it becomes a heterogeneous dynamic panel data model in \citet{pesaran1995estimating}. When $b_i=b$ for all $i$ (i.e., all exposure parameters are homogeneous) and $X_{it}$ is absent, it collapses to the standard homogeneous dynamic panel data model studied by \citet{hahn2002asymptotically}.

For model (\ref{eq: main model}), we develop a two-step least squares (LS) estimation procedure to learn the heterogeneous exposure parameters $b_i$ and fixed effects $C_i$ in step one, and then the homogeneous matrix $D$ in step two. Under conditions that require cross-sectional independence but allow for conditional heteroskedasticity, we establish the consistency and asymptotic normality of all LS estimators when \(N\) and \(T\) diverge at the same rate. Particularly, the LS estimator of $D$ in step two is $\sqrt{NT}$-consistent and asymptotically normal with an asymptotic bias of order $T^{-1}$. This bias arises from estimating the exposure parameters $b_i$ and fixed effects $C_i$ in step one, a phenomenon that reflects the manifestation of the classical incidental-parameter problem (\citealp{neyman1948consistent}; \citealp{nickell1981bias}) under our semi-homogeneous structure. To remove this bias, we further apply the analytical method to construct a bias-corrected LS estimator of $D$ and justify its validity. Moreover, we construct a pooling test to examine whether all exposure parameters $b_i$ are the same, and derive its limiting distributions under both the null and local alternative hypotheses.

 By applying model \eqref{eq: main model}, we obtain empirical evidence of common dynamic mechanisms with heterogeneous exposure across units in housing market data and retail data. In the first housing market application, house price and rent price (in terms of growth rate) display a common momentum pattern across 16 countries: They positively respond to their own shocks and to shocks of several economic indicators (including employment rate, consumer price index, and gross domestic product), with these responses exhibiting a decaying trend. Alongside this common pattern, the magnitude and persistence of those responses vary across countries, a phenomenon of heterogeneity that is primarily determined by the heterogeneous exposure parameters. Notably, the responses of rent prices to shocks in house prices, employment rate, and gross domestic product often peak after several quarters for many countries, reflecting the gradual adjustment of rent prices due to staggered lease renewals and rent reviews. Similarly, this pattern of delayed peaks also appears in the responses of house price to shocks in rent prices and consumer price index, consistent with sellers gradually adjusting their price to stay near the market average.

In the retail application, for all 19 product categories considered, the responses of sales volume (in growth rate) and gross margins (in growth) to their own shocks and promotion shocks (including price reduction and bonus buy) reverse direction and exhibit gradually decaying oscillations. This common reversal pattern is accompanied by the heterogeneity in amplitude and persistence of these oscillations across categories, largely reflecting the heterogeneity of the exposure parameters. Implied by the reversal response pattern to promotion shocks, promotion can contemporaneously raise sales volume and lower gross margins, but its effect tends to reverse and diminish in the subsequent time period, as it may have preemptively satisfied a portion of future demand.

\subsection{Related Literature and Outline}

It is apparent that our semi-homogeneous PVAR model in \eqref{eq: main model} is a new member of the family of PVAR models. See \cite{canova2013panel} for a survey of PVAR models. \citet{holtz1988estimating} provide an early formulation of the homogeneous PVAR structure:
\begin{align*}
    Y_{it}
    =
    C_i + \sum_{\ell=1}^{L}A_{\ell}Y_{i,t-\ell}
    +U_{it},
\end{align*}
where $L\geq 1$ is the order, and $A_{\ell}$ are common autoregressive matrices to
ensure that all units share the same dynamic relationships. When $N$ is large but $T$ is small, \citet{binder2005estimation} develop a transformed-likelihood approach for homogeneous PVARs that may contain unit roots and cointegrating relationships. When both \(N\) and \(T\) are large, \citet{hahn2002asymptotically} show for a first-order homogeneous PVAR that the within estimator has an asymptotic bias that affects asymptotic inference and derive its analytical bias correction. See \citet{dhaene2016bias} for the extension of this correction to higher-order homogeneous PVARs and the associated impulse-response functions.

The PVAR models can also be heterogeneous, with autoregressive matrices varying across units as follows:
\begin{align}\label{model_2_3}
    Y_{it}
    = C_i +
    \sum_{\ell=1}^{L}A_{i\ell}Y_{i,t-\ell}
    +U_{it},
\end{align}
where $A_{i\ell}$ allows each unit to have its own dynamic relationships.
%As summarized by \citet{canova2013panel}, approaches to heterogeneous PVAR models differ in how they combine information across units.
When $L=1$, \cite{rebucci2010estimating} follows the mean group idea of \cite{pesaran1995estimating} to adopt a random-coefficient formulation: $A_{i1}=A_{1}+\eta_{i1}$ for a random vector $\operatorname{vec}(\eta_{i1})$ with a zero mean and a constant covariance matrix.
Under this setting, all $A_{i1}$ are required to have a central tendency $A_{1}$, thereby limiting the understanding of heterogeneity patterns. Notably, when $X_{it}$ is absent, the semi-homogeneous PVAR model in model (\ref{eq: main model}) is related to model (\ref{model_2_3}) with $L=1$ and $A_{i1}=b_iD$.
Compared with the heterogeneous PVAR model in  \cite{rebucci2010estimating}, the semi-homogeneous PVAR model employs $D$ instead of $A_{1}$ to represent the common mechanism; more importantly, it enables capturing general diverse heterogeneity patterns with meaningful interpretations, since all $b_i$ are not constrained to a certain central tendency, and they reflect cross-sectional differences in the intensity of the impact of $Y_{i,t-1}$ (or $X_{it}$) on $Y_{it}$ (see our two applications below). It is worth noting that
\cite{jarocinski2010responses} considers the case of $L\geq 1$, adopting a similar random-coefficient structure as \cite{rebucci2010estimating}. With a minor modification, the semi-homogeneous PVAR model can also be extended to the higher-order case by including more lagged variables in $W_{it}$.

Moreover, we shall mention that our estimation theory relates to the literature on
incidental-parameter bias in large panels. Such bias can affect inference when $N$ and $T$ grow at the same rate, so it requires a correction. See, for example, the analytical bias correction method developed for nonlinear panel models in \cite{hahn2004jackknife} and  \cite{fernandez2011bias} and for dynamic panel models in \cite{hahn2006reducing} and  \cite{hahn2011bias}. In addition, our pooling test is based on the idea of \cite{swamy1970efficient} to measure the squared distance between $b_i$ and the average of $b_i$ across units. Similar testing ideas have been adopted for dynamic panel data models in \cite{pesaran2008testing} and \cite{blomquist2013testing}. See \cite{phillips2003dynamic} and \cite{su2013testing} for other methods on testing the heterogeneity of slope coefficients.

The remaining paper proceeds as follows.
Section~\ref{sec: est} introduces the two-step LS estimation procedure, establishes the asymptotic properties of the LS estimators, and develops the bias correction. Section~\ref{sec: test} presents the pooling test and derives its limiting distributions. Section~\ref{sec: simulation} reports the Monte Carlo results. Section~\ref{sec: empirical study} presents two empirical applications. Section~\ref{sec: conclusion} concludes. Technical proofs are collected in the supplementary materials.

Throughout the paper, $\mathcal{R}=(-\infty,\infty)$, $I_n$ denotes the identity matrix of dimension $n$, and $0_{m\times n}$ denotes the $m\times n$ matrix of zeros. For a matrix $B\in\mathcal{R}^{m\times n}$, $B^\prime$, $\operatorname{vec}(B)$, $\operatorname{tr}(B)$, and $B^{-1}$, denote its transpose, column-wise vectorization, trace, and inverse (when $m=n$),  respectively. The symbols $\otimes$ and $\lVert\cdot\rVert$ denote the Kronecker product and the Frobenius norm, respectively; $\rho(\cdot)$ denotes the spectral radius of a square matrix; $\lambda_{\min}(\cdot)$ denotes the minimum eigenvalue of a symmetric matrix. Moreover, $\sigma(\cdot)$ represents the $\sigma$-field generated by a sequence of random variables. In addition, \text{``}$\overset{d}{\longrightarrow}$\text{''} denotes convergence in distribution, \text{``}$\overset{p}{\longrightarrow}$\text{''} denotes convergence in probability, $O(1)$ denotes a generic bounded constant, and $o_p(1)$ ($O_p(1)$) denotes a sequence of random variables converging to zero (bounded) in probability. When applied to a vector or matrix, $o_p(1)$ and $O_p(1)$ are understood component-wise.

\section{Two-step LS Estimation}\label{sec: est}

\subsection{Estimation Procedure}

In this section, we propose a two-step LS estimation for model \eqref{eq: main model}. Write $D=(d_{jk})$. Denote $\beta_i = \operatorname{vec}\left(C_i,b_iD\right) \in \mathcal{R}^{m(m+p+1)}$  and $Z_{it} = \left(1,W_{it}^{\prime}\right)^{\prime} \in \mathcal{R}^{m+p+1}$. Then, model (\ref{eq: main model}) can be re-written as
    \begin{align}\label{equiv_spe_1}
        Y_{it}
        =
        (Z_{it}^\prime\otimes I_m)\beta_i+U_{it}.
    \end{align}

In the first step, based on (\ref{equiv_spe_1}), we estimate $\beta_i$ by its LS estimator:
 \begin{align} \label{eq: step1 ols}
        \hat{\beta}_i = \bigg[\Big(\sum_{t=2}^T Z_{it}Z_{it}^\prime\Big)^{-1}\otimes I_m\bigg]\Big(\sum_{t=2}^TZ_{it}\otimes Y_{it}\Big),
    \end{align}
for each $i = 1,\ldots, N$. According to the definition of $\beta_i$ and the fact that $d_{11}=1$, we then estimate $C_i$ and $b_i$ using
    \begin{align} \label{eq: step1 bi hat Ci hat}
        \hat{C}_i = S_C\hat{\beta}_i \quad \text{and} \quad \hat{b}_i = S_b\hat{\beta}_i,
    \end{align}
  respectively,  where
    \begin{align}\label{eq: S_c, S_b}
    \begin{split}
        &S_C = \big(I_m,0_{m \times m(m+p)}\big) \in \mathcal{R}^{m\times m(m+p+1)} \\
        &\mbox{ and } S_b = \big(0_{1\times m},1,0_{1 \times (m(m+p)-1) }\big)\in \mathcal{R}^{1\times m(m+p+1)}.
    \end{split}
    \end{align}

In the second step, we stack all unknown parameters in $D$ to form
\begin{align*}
    \theta
    =
    \big(
        d_{12},\ldots,d_{1,m+p},
        d_{21},\ldots,d_{2,m+p},
        \ldots,
        d_{m1},\ldots,d_{m,m+p}
    \big)^\prime
    \in\mathcal{R}^{m(m+p)-1},
\end{align*}
and define
\begin{align*}
    J = \big(e_2,\ldots,e_{m(m+p)}\big)
    =   \begin{pmatrix}
        0_{1\times[m(m+p)-1]}\\
        I_{m(m+p)-1}
    \end{pmatrix} \in \mathcal{R}^{m(m+p)\times[m(m+p)-1]},
\end{align*}
where $e_j$ denotes the $j$-th standard basis vector in
$\mathcal{R}^{m(m+p)}$. As $d_{11}=1$, we have
$\operatorname{vec}(D^\prime) = e_1+J\theta$, which implies
    \begin{align*}
        DW_{it}
        &=
        \big(I_m\otimes W_{it}^\prime\big)
        \operatorname{vec}(D^\prime)=
        \big(I_m\otimes W_{it}^\prime\big)e_1
        +
        \big(I_m\otimes W_{it}^\prime\big)J\theta.
    \end{align*}
Thus, we can re-write model (\ref{eq: main model}) as
    \begin{align}
        Y_{it}-\hat{C}_i
        -\hat{b}_i
        \big(I_m\otimes W_{it}^\prime\big)e_1
        ={}&
        \hat{b}_i
        \big(I_m\otimes W_{it}^\prime\big)J\theta
        +\tilde{U}_{it},
        \label{eq: restricted second step}
    \end{align}
    where $\tilde{U}_{it}
        =
        DW_{it}(b_i-\hat{b}_i)
        +C_i-\hat{C}_i+U_{it}$.
  Treating $\tilde{U}_{it}$ as error terms in (\ref{eq: restricted second step}), we obtain the LS estimator of $\theta$:
    \begin{align}\label{eq: LSE D}
    \begin{split}
        \hat{\theta}
        ={}&
        \bigg[
            \sum_{i=1}^{N}\sum_{t=2}^{T}
            \hat{b}_i^2
            J^\prime
            \big(
                I_m\otimes
                W_{it}W_{it}^\prime
            \big)
            J
        \bigg]^{-1}
        \\
        &\quad\times
        \bigg[
            \sum_{i=1}^{N}\sum_{t=2}^{T}
            \hat{b}_i
            J^\prime
            \big(I_m\otimes W_{it}\big)
            \bigg\{
                Y_{it}-\hat{C}_i
                -\hat{b}_i
                \big(I_m\otimes W_{it}^\prime\big)e_1
            \bigg\}
        \bigg].
    \end{split}
    \end{align}
Consequently, we estimate $D$ via $\hat{D}$ which is computed as
     $\operatorname{vec}(\hat{D}^\prime) = e_1+J\hat{\theta}$.

\subsection{Asymptotic Properties} \label{sec: theory}

Denote $\mathcal{F}_{i,t} = \sigma(Y_{is},X_{i,s+1}:s \leq t)$. To derive the asymptotic properties of the proposed LS estimators, we impose the following assumptions that hold uniformly in $i$:

\begin{assumption} \label{assume: U_it}
    (i) $\{(U_{it}',X_{it}')'\}$ are independent across $i$. (ii) $\{(U_{it}',X_{it}')'\}$ is strictly stationary and ergodic in $t$. (iii) For $\forall t$, we have $E[U_{it}|\mathcal{F}_{i,t-1}] = 0_{m\times 1}$, $E\lVert U_{it}\rVert ^{4+2\delta} < \infty$, and $E\lVert X_{it}\rVert ^{4+2\delta} < \infty$, for some $\delta >0$.
\end{assumption}

\begin{assumption}\label{assume: stationary}
    $|b_i|\cdot \rho(A) <1$.
\end{assumption}

\begin{assumption} \label{assume: mixing}
    (i) $W_{it}$ is $\alpha$-mixing with $\sum_{r=0}^\infty r\alpha(r)^{\frac{\delta}{2+\delta}} < \infty$ for $\delta$ defined in Assumption \ref{assume: U_it}, where $\alpha(\cdot)$ is the strong mixing coefficient.
    (ii) $\Gamma_i = E[Z_{it}Z_{it}^\prime]$ is positive definite.
\end{assumption}

Assumption \ref{assume: U_it}(i) requires cross-sectional independence, as done in \cite{hahn2002asymptotically}. This requirement is not necessary and could be relaxed by imposing some high-order weakly cross-sectional and serial dependence conditions, along the lines of \cite{halunga2017heteroskedasticity} and \cite{pu6725481testing}; see also the numerical evidence in Section \ref{sec: simulation} below. In terms of theoretical derivation, we nevertheless maintain the cross-sectional independence condition to avoid much more involved mathematical details. In terms of practical use, we could preprocess the data using the cross-sectional demean implementation (as done in  \cite{bond2010capital}) to reduce the cross-sectional dependence. Assumption \ref{assume: U_it}(ii) imposes strict stationarity and ergodicity conditions. Assumption \ref{assume: U_it}(iii) enforces a martingale-difference condition on $U_{it}$ that allows for conditional heteroskedasticity and is therefore weaker than the condition of i.i.d. disturbances in \cite{hahn2002asymptotically}. Together with Assumption \ref{assume: U_it}(ii), Assumption \ref{assume: stationary} guarantees the existence of a strictly stationary solution for ${Y_{it}}$. Assumption \ref{assume: mixing} collects sufficient weak serial dependence and regularity conditions for the asymptotic analysis. Similar technical conditions appear in \cite{dhaene2015split}, \cite{bai2017inferences}, and \cite{halunga2017heteroskedasticity}.

Based on the aforementioned assumptions, we first establish the asymptotic normality of $\hat{C}_i$ and $\hat{b}_i$ in (\ref{eq: step1 bi hat Ci hat}).

\begin{theorem} \label{thm: b,C normality}
    Suppose that Assumptions \ref{assume: U_it}--\ref{assume: mixing} hold. Then, for each fixed $i$, we have
    \begin{align*}
        \sqrt{T}\big(\hat{C}_i-C_i\big)\overset{d}{\longrightarrow} N\big(0,\Sigma_{C_i}\big)  \quad \text{and} \quad  \sqrt{T}\big(\hat{b}_i - b_i\big) \overset{d}{\longrightarrow} N\big(0,\sigma_{b_i}^2\big)
    \end{align*}
   as $T\to\infty$,  where $\Sigma_{C_i} = S_C\Sigma_iS_C^{\prime}$ and $\sigma_{b_i}^2 = S_b\Sigma_iS_b^{\prime}$ with $\Sigma_i = E[\Gamma_i^{-1} Z_{it}Z_{it}^\prime\Gamma_i^{-1}  \otimes U_{it}U_{it}^\prime]$.
\end{theorem}

Next, we study the asymptotic distribution of $\hat \theta$ in (\ref{eq: LSE D}). To facilitate this, we need some additional notation:
\begin{align*}
    \Delta_1 &= -\frac{1}{N}\sum_{i=1}^N b_i\Delta_{1i},\quad
    \Delta_2 = -\frac{1}{N}\sum_{i=1}^N b_i\Delta_{2i}\Pi_{i,W^2}D^\prime, \quad
    \Delta_3 = -\frac{1}{N}\sum_{i=1}^N \sigma_{b_i}^2\Pi_{i,W^2}D^\prime,\\
    \Delta_4 &= -\frac{1}{N}\sum_{i=1}^N \Pi_{i,W}E\big[e_b^\prime\Gamma_i^{-1}Z_{it}e_l^\prime U_{it}\cdot e_c^\prime\Gamma_i^{-1}Z_{it}U_{it}^\prime\big],\quad
    \Delta_5 = -\frac{1}{N}\sum_{i=1}^N b_i\Delta_{5i},\\
    \Delta_6 &= -\frac{1}{N}\sum_{i=1}^N b_i\Pi_{i,W}\Delta_{6i}, \quad
    \Delta_7 = \frac{1}{N}\sum_{i=1}^N E\big[e_b^\prime\Gamma_i^{-1}Z_{it}\cdot e_l^\prime U_{it}\cdot W_{it}U_{it}^\prime\big],
\end{align*}
where
\begin{align} \label{eq: def Delta1i}
\begin{split}
    &\Delta_{1i} = \frac{1}{T}\sum_{t_2<t_1}E\Big[\big(W_{it_1}W_{it_1}^\prime-\Pi_{i,W^2}\big)D^\prime\cdot e_b^\prime\Gamma_i^{-1}Z_{it_2}\cdot e_l^\prime U_{it_2}\Big],\\
    &\Delta_{2i} = \frac{1}{T}\sum_{t_2<t_1}E\Big[e_b^\prime\Gamma_i^{-1}\big(\Gamma_i-Z_{it_1}Z_{it_1}^\prime\big)\Gamma_i^{-1}Z_{it_2}\cdot e_l^\prime U_{it_2}\Big],\\
    &\Delta_{5i} = \frac{1}{T}\sum_{t_2<t_1}E\Big[\big(W_{it_1}-\Pi_{i,W}\big)\cdot e_c^\prime\Gamma_i^{-1}Z_{it_2}\cdot U_{it_2}^\prime\Big],\\
    &\Delta_{6i} = \frac{1}{T}\sum_{t_2<t_1}E\Big[e_c^\prime\Gamma_i^{-1}\big(\Gamma_i-Z_{it_1}Z_{it_1}^\prime\big)\Gamma_i^{-1}Z_{it_2}\cdot U_{it_2}^\prime\Big],\\
    &\Pi_{i,W^2} = E[W_{it}W_{it}^\prime],\,\,\,\Pi_{i,W} = E[W_{it}],\,\,\,e_b = (0,1,0,\dots,0)^\prime \in \mathcal{R}^{ m+p+1},\\
    &e_l=(1,0,\dots,0)^\prime \in \mathcal{R}^{m},\,\,\,e_c=(1,0,\dots,0)^\prime\in \mathcal{R}^{m+p+1}.
\end{split}
\end{align}
Furthermore, we define $\Omega_i  = E[\nu_{it} \nu_{it}']$, where
\begin{align} \label{eq: def nu it}
\begin{split}
     \nu_{it} =&b_i\Big(-(D\otimes I_{m+p})\operatorname{vec}(\Pi_{i,W^2})\cdot  (e_b^\prime\Gamma_i^{-1}Z_{it}) \cdot (e_l^\prime U_{it})\\
        &- (I_m\otimes \Pi_{i,W})e_c^\prime\Gamma_i^{-1} Z_{it}U_{it} +(I_m\otimes W_{it})U_{it}\Big).
\end{split}
\end{align}

Since $\hat{\theta}$ is constructed using the whole panel of data, its asymptotic distribution requires three more technical assumptions.

\begin{assumption}\label{assume: large NT}
     $(N,T) \to \infty$ jointly with $N / T \to \omega$, where $\omega \in [0, \infty)$ is a fixed constant.
\end{assumption}

\begin{assumption}\label{assume: Pi W converge}
$N^{-1}\sum_{i=1}^N b_i^2 \Pi_{i,W^2} \to \Pi_{W^2}$ as $N \to \infty$, where $\Pi_{W^2}\in \mathcal{R}^{(m+p)\times (m+p)}$ is positive definite.
\end{assumption}

\begin{assumption}\label{assume: Delta, Omega}
    $\operatorname{vec}\left(\sum_{l=1}^7\Delta_l\right)
        \to\Delta
        \,\,\mbox{and}\,\,
       N^{-1}\sum_{i=1}^N\Omega_i
        \to\Omega$, as $(N,T) \to \infty$ jointly, where $\Omega$ is positive definite.
\end{assumption}

 Assumption \ref{assume: large NT} accommodates the often used joint asymptotic framework for large panel data models, allowing both $N$ and $T$ to diverge at the same rate.
 Assumption \ref{assume: Pi W converge} imposes a regularity condition for the asymptotic analysis. Assumption \ref{assume: Delta, Omega} specifies convergence conditions for averages to establish the asymptotic bias and variance of $\hat{\theta}$. Notably, Assumption \ref{assume: U_it} provides sufficient moment conditions to ensure that all expectations involved in $\Delta_l$ are well defined, and Assumption \ref{assume: mixing} offers a mixing condition to secure the finiteness of $\Delta_{si}$ for $s=1, 2, 5$, and $6$.

 % For Assumption \ref{assume: Delta, Omega}, the moment and stationarity conditions in Assumptions \ref{assume: U_it}--\ref{assume: mixing} ensure that the relevant population moments in $\Delta_l$ and $\Omega_i$ are finite. The mixing condition controls the contribution of large lag moments to the $\Delta_l$. Assumption \ref{assume: Delta, Omega} further requires the sum of the bias components and the cross-sectional average of the variance components to converge to finite limits as $N$ and $T$ diverge jointly. We are now ready to establish the asymptotic distribution of $\hat \theta$.

Now, we are ready to present the asymptotic distribution of $\hat \theta$.

\begin{theorem} \label{thm: D normality}
    Suppose that Assumptions \ref{assume: U_it}--\ref{assume: Delta, Omega} hold. Then, we have
    \begin{align*}
        \sqrt{NT}\bigg(\hat{\theta}-\theta-\frac{1}{T}\Delta_{\theta}\bigg)
        \overset{d}{\longrightarrow}
        N\big(
            0,
            \Omega_{\theta}
        \big),
    \end{align*}
    where
    \begin{align*}
        \Delta_{\theta}
        =
        \Big[
            J^\prime
            \big(I_m\otimes\Pi_{W^2}\big)
            J
        \Big]^{-1}
        J^\prime\Delta\,\,\mbox{and}\,\,
        \Omega_{\theta} =
        \Big[J^\prime\big(I_m\otimes\Pi_{W^2}\big)J\Big]^{-1}
        J^\prime\Omega J\Big[ J^\prime\big(I_m\otimes\Pi_{W^2}\big) J\Big]^{-1}.
    \end{align*}
\end{theorem}

\vspace{2mm}

Theorem \ref{thm: D normality} implies that
$\sqrt{NT}(\hat{\theta}-\theta)
        \overset{d}{\longrightarrow}
        N(
            \sqrt{\omega}\Delta_{\theta},
            \Omega_{\theta}
        )$, so $\hat \theta$ is $\sqrt {NT}$-consistent, but its asymptotic normal distribution has a nonzero mean $\sqrt{\omega}\Delta_\theta$ when $N/T\to\omega>0$. This nonzero mean is caused by the asymptotic bias $\Delta_{\theta}/T$, which arises from the plug-in estimators of heterogeneous exposure parameters $b_i$ and fixed effects $C_i$ for estimating $\theta$ (i.e., the homogeneous parameter matrix $D$) in the second step. The phenomenon is closely related to the classical incidental-parameter bias in homogeneous dynamic panel models (\citealp{hahn2002asymptotically}), since when estimating $\theta$, both $b_i$ and $C_i$ are nuisance parameters specific only to unit $i$ but their number $N$ diverges.

\subsection{Bias Correction}

As $\Delta$ in Theorem \ref{thm: D normality} has an analytical form, we can estimate it using
 $\hat{\Delta}
        = \operatorname{vec}\left( \sum_{l=1}^7\hat{\Delta}_l
        \right)$,
        where $\hat{\Delta}_l$ is the estimator of $\Delta_l$. Here, $\hat{\Delta}_1$, $\hat{\Delta}_2$, $\hat{\Delta}_5$, and $\hat{\Delta}_6$ are constructed using the heteroskedasticity and autocorrelation consistent (HAC) estimation method in \cite{newey1986simple}, and the remaining three $\hat{\Delta}_l$ are proposed via the plug-in estimation method. See the details in Appendix \ref{Append: notation}.

Based on $\hat{\Delta}$, we are able to estimate $\Delta_{\theta}/T$ via $\hat{\Delta}_{\theta}/T$, leading to the following bias-corrected estimator of $\theta$:
    \begin{align}
        \hat{\theta}_{bc} =\hat{\theta}-\frac{1}{T}\hat{\Delta}_{\theta},
        \label{eq: est theta bc}
    \end{align}
where
  \begin{align*}
        \hat{\Delta}_{\theta} =
        \Big[ J^\prime\big(I_m\otimes\hat{\Pi}_{W^2}\big)J \Big]^{-1}J^\prime\hat{\Delta}
        \,\,\mbox{with}\,\,   \hat \Pi_{W^2} = \frac{1}{N(T-1)}\sum_{i=1}^N\sum_{t=2}^T\hat{b}_i^2 W_{it}W_{it}^\prime.
    \end{align*}
Consequently, we can also get $\hat D_{bc}$, the corresponding bias-corrected estimator of $D$,
which is computed according to $\operatorname{vec}(\hat{D}_{bc}^\prime)=e_1+J\hat{\theta}_{bc}$.

To establish the asymptotic distribution of $\hat \theta_{{bc}}$, we require a stronger moment condition than that in Assumption \ref{assume: U_it}(iii).

    \begin{assumption}\label{assume: 8+delta moment}
        $E\lVert U_{it}\rVert ^{8+4\delta} < \infty \,\,\mbox{and}\,\,E\lVert X_{it}\rVert ^{8+4\delta} < \infty$ uniformly in $i$ and $t$, where $\delta$ is defined in Assumption \ref{assume: U_it}.
    \end{assumption}

   \begin{theorem} \label{thm: consist bias}
        Suppose that Assumptions \ref{assume: U_it}--\ref{assume: 8+delta moment} hold. Then, we have
        \begin{align*}
            \sqrt{NT}\big(\hat{\theta}_{bc}-\theta\big)
            \overset{d}{\longrightarrow}
            N\big(0,\Omega_{\theta}\big).
        \end{align*}
    \end{theorem}

\begin{remark}\label{remark_1}
Using Theorem \ref{thm: consist bias}, we can detect whether each parameter of $\theta$ is insignificant via the classical t-test. If there are any insignificant parameters, we set them to zero and then re-estimate the remaining significant parameters. Specifically, let
 $\mathcal S=\{s_1<\cdots<s_q\}\subseteq\{2,\ldots,m(m+p)\}$ index all significant parameters of $\operatorname{vec}(D^\prime)$ that need to be estimated.
 Moreover, let $\theta_{\mathcal S}$ collect these significant parameters in the same order. Then,   $\operatorname{vec}(D^\prime)
        =e_1+J_{\mathcal S}\theta_{\mathcal S}$, where
    $
        J_{\mathcal S}=(e_{s_1},\ldots,e_{s_q})
        \in\mathcal R^{m(m+p)\times q}.
    $
Consequently, the LS estimator of $\theta_{\mathcal{S}}$, together with its bias correction and asymptotic covariance, can be obtained by using $J_{\mathcal S}$ in place of $J$ in the corresponding formulas.
% For fixed and correctly specified restrictions, the conclusion of Theorem~\ref{thm: consist bias} is still valid under the corresponding regularity conditions, with $\theta$ and $\Omega_\theta$ replaced by $\theta_{\mathcal S}$ and $\Omega_{\theta_{\mathcal S}}$, respectively.
\end{remark}

From the results of Theorems \ref{thm: D normality}--\ref{thm: consist bias}, we know that our analytical bias correction method can remove the asymptotic bias of $\hat \theta$ without affecting its asymptotic variance.

\begin{figure}[htpb]
\centering
\caption{Empirical density of $\{(\hat{\theta}_{1}-\theta_{1})/\hat{\omega}_{1}\}$ (dashed line) and that of $\{(\hat{\theta}_{bc,1}-\theta_{1})/\hat{\omega}_{bc,1}\}$ (dash-dotted line), together with the density of N(0, 1) (solid line).}\label{fig: normality: BC}
\includegraphics[width=5in]{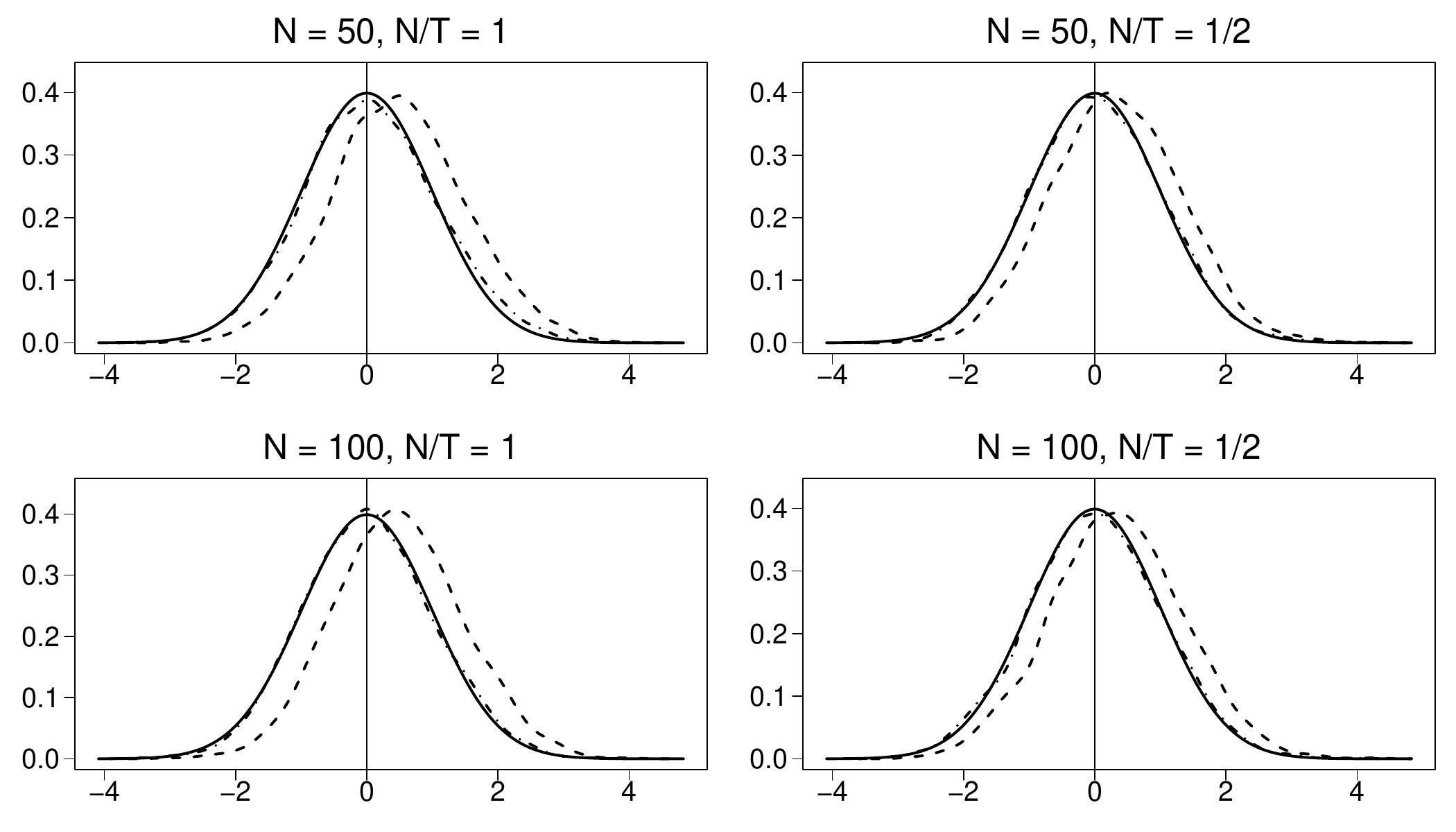}
\end{figure}

To end this section, we provide some numerical evidence to illustrate the effectiveness of our bias correction method. Specifically, we generate panel data of size $N\times T$ from the semi-homogeneous PVAR model in \eqref{eq: sim model} with the setting of M1 in Section \ref{sec: simulation}, and then compute $\hat{\theta}$ and $\hat{\theta}_{bc}$. Based on 5000 replications, Fig\,\ref{fig: normality: BC} plots the empirical densities of $\{(\hat{\theta}_{1}-\theta_{1})/\hat{\omega}_{1}\}$ and $\{(\hat{\theta}_{bc,1}-\theta_{1})/\hat{\omega}_{bc,1}\}$, where $\theta_{1}$ is the first entry of $\theta$ (i.e., the $(1, 2)$-th entry of $D$),  $\hat{\theta}_{1}$ and $\hat{\theta}_{bc,1}$ are the first entries of $\hat{\theta}$ and $\hat{\theta}_{bc}$, respectively, and $\hat{\omega}_{1}$ and $\hat{\omega}_{bc,1}$ are the plug-in estimators of the asymptotic standard deviations of
$\hat{\theta}_{1}$ and $\hat{\theta}_{bc,1}$, respectively. From this figure, it is clear that the empirical density of $\{(\hat{\theta}_{1}-\theta_{1})/\hat{\omega}_{1}\}$ largely deviates from $N(0,1)$ in all considered cases, while that of $\{(\hat{\theta}_{bc,1}-\theta_{1})/\hat{\omega}_{bc,1}\}$ approaches $N(0,1)$ showing the good performance of our bias correction method.

\section{Pooling Test} \label{sec: test}

Heterogeneity of $b_i$ is crucial for the semi-homogeneous structure of model (\ref{eq: main model}).
To examine this heterogeneity, we aim to test the following hypotheses:
\begin{align*}  %\label{eq: H0 H1}
\begin{split}
    H_0:b_i=b,\,\,\mbox{for}\,\,\forall i \,\,
    \mbox{ v.s. }\,\, H_a:b_i\neq b_j \,\,\mbox{for some } i\neq j.
\end{split}
\end{align*}
Under $H_0$, all heterogeneous exposure parameters $b_i$ are the same, so all units can be pooled together to estimate $b$. Under $H_a$, there is heterogeneity of $b_i$ across units, making the learning of each $b_i$ necessary, as done in (\ref{eq: step1 bi hat Ci hat}).

Ideally, we should check $H_0$ by looking at the squared deviations $(b_i-b)^2$ across all units. However, since $b$ is unobserved, we follow \cite{swamy1970efficient} to measure the squared distance between $b_i$ and the average of $b_i$. Consequently, after estimating $b_i$ via $\hat{b}_i$, we construct the following centered and standardized pooling test statistic:
\begin{align}\label{eq: Q test}
    Q=\frac{N^{-1/2}\sum_{i=1}^N\Big(T(\hat b_i-\bar b)^2-\hat\sigma_{b,b_i}^2\Big)}{\sqrt{N^{-1}\sum_{i=1}^N2\hat\sigma_{b,b_i}^4}},
\end{align}
where $\bar b=N^{-1}\sum_{i=1}^N\hat b_i$, and $\hat\sigma_{b,b_i}^2$ is the estimator of $\sigma_{b_i}^2$ in Theorem \ref{thm: b,C normality} defined as
\begin{align} \label{eq: hat sigmab}
     \hat \sigma_{b,b_i}^2 =  S_b \bigg(\frac{1}{T-1}\sum_{t=2}^T \hat \Gamma_i^{-1} Z_{it}Z_{it}^\prime\hat \Gamma_i^{-1}  \otimes \hat U_{b,it} \hat U_{b,it}^\prime\bigg) S_b^{\prime},
\end{align}
with
\begin{align} \label{eq: hat sigmai, Uit, gammai}
    \hat U_{b,it} = Y_{it} - \hat C_i - \bar b \hat D_{bc}W_{it} \quad \mbox{and}\quad
    \hat \Gamma_i = \frac{1}{T-1}\sum_{t=2}^T Z_{it}Z_{it}^\prime.
\end{align}
It is worth noting that we take $\bar{b}$ as an estimator of $b_i$ to compute residuals $\hat{U}_{b,it}$ in (\ref{eq: hat sigmai, Uit, gammai}). This is because under $H_0$, all $b_i$ equal $b$ and thus
$\bar{b}$, as a pooling estimator of $b$, estimates $b_i$ more accurately than $\hat{b}_i$. This implementation can improve the size performance of $Q$, especially when $N$ and $T$ are small.

To derive the asymptotic distribution of $Q$, we impose the following technical assumption.

\begin{assumption} \label{assume: cumulative}
    For $j_1,\dots,j_{2l} \in \{1,\dots,2m+p+1\}$, and $l=3,4$,
    \begin{align*}
        \sum_{t_1,\dots,t_l=1}^{T}
        \left| \operatorname{cum}\!\left( (\varpi_{it_1})_{(j_1,j_2)},\dots,(\varpi_{it_l})_{(j_{2l-1},j_{2l})} \right) \right|
        =O(T) \,\,\mbox{uniformly in}\,\,i,
    \end{align*}
    where $(\varpi_{it})_{(j_1,j_2)}$ is the $(j_1,j_2)$-th entry of $V_{it}V_{it}'$ and $V_{it} = (Z_{it}',U_{it}')' \in \mathcal{R}^{2m+p+1}$.
\end{assumption}

Assumption \ref{assume: cumulative} specifies higher-order short-range serial
dependence conditions on the process $V_{it}V_{it}'$ by requiring its third- and fourth-order joint cumulants to be sufficiently summable. See similar technical conditions used in \cite{hahn2002asymptotically}. This assumption is valid, for example, when $V_{it}$ is $\alpha$-mixing with a sufficiently fast decay rate and possesses uniformly bounded moments of sufficiently high order.

Now, we are ready to present the limiting null distribution of $Q$.
\begin{theorem}\label{thm: Q test H0}
    Suppose that Assumptions \ref{assume: U_it}--\ref{assume: cumulative} hold. Then, under $H_0$, we have
    \begin{align*} %\label{eq: Q normal}
       Q \overset{d}{\longrightarrow}N(0,1).
    \end{align*}
\end{theorem}

As a large positive value of $Q$ gives evidence against $H_0$, we set the rejection region of $Q$ as $\{Q > cv_{\alpha}\}$, where $cv_\alpha$ is the $\alpha$th upper quantile of $N(0,1)$, and $\alpha\in(0,1)$ is the significance level.

To characterize the asymptotic local power of $Q$, we consider the local alternative:
\begin{align*}
    H_{a,NT}: b_i = b+\frac{\pi_i}{N^{1/4}T^{1/2}},
\end{align*}
where $\pi_i$ are all fixed constants satisfying $|\pi_i|\leq K_\pi$ for $\forall i$ and a finite constant $K_\pi>0$. The following theorem establishes the limiting distribution of $Q$ under $H_{a,NT}$.

\begin{theorem}\label{thm: Q test H1}
    Suppose that Assumptions \ref{assume: U_it}--\ref{assume: cumulative} hold and
    \begin{align}\label{assume: delta_test}
        \bigg(\frac{2}{N}\sum_{i=1}^{N}\sigma_{b_i}^{4}\bigg)^{-1/2}
        \bigg[
        \frac{1}{N}\sum_{i=1}^{N}\pi_i^{2}
        -
        \bigg(\frac{1}{N}\sum_{i=1}^{N}\pi_i\bigg)^{2}
        \bigg]
        \to \delta_{\mathrm{test}} \in[0,\infty) \mbox{ as } N\to \infty.
    \end{align}
    Then, under $H_{a,NT}$, we have
    \begin{align*}
         Q \overset{d}{\longrightarrow}N(\delta_{\mathrm{test}},1).
    \end{align*}
\end{theorem}
% Note that $ N^{-1}\sum_{i=1} ^N \pi_i^2 - \big( N^{-1}\sum_{i=1} ^N \pi_i\big)^2 \geq 0$ via the Cauchy–Schwarz inequality, where equality holds when all $\pi_i$ are identical. Hence, when $\pi_i$ are non-identical (i.e., $b_i$ are heterogeneous across units), we have $\delta_{\text{test}}>0$, implying the nontrivial local power of $Q$ to detect $H_{a,NT}$.

Note that $Q$ has nontrivial local power against $H_{a,NT}$ whenever $\delta_{\mathrm{test}}>0$. This condition holds if a nonzero fraction of units have $\pi_i$'s that are bounded away from their cross-sectional mean as $N\to\infty$. Such an alternative allows a subset of units to share the same exposure parameter.

\section{Simulations}\label{sec: simulation}
\subsection{Simulation for Two-step LS Estimation} \label{sec: sim est}
We first evaluate the finite sample performance of the
LS estimators $\hat b_i$ and $\hat C_i$ in \eqref{eq: step1 bi hat Ci hat} and $\hat \theta$ in \eqref{eq: LSE D}, together with the bias-corrected LS estimator $\hat \theta_{bc}$ in \eqref{eq: est theta bc}. Specifically, we generate 5000 replications of sample size $N \times T$ from the following semi-homogeneous PVAR model:
\begin{align}\label{eq: sim model}
    Y_{it} = C_i + b_i D W_{it} + U_{it}, \,\,\mbox{ for }i=1,\ldots,N \text{ and } t=1,\ldots, T,
\end{align}
where $N\in \left\{25,50,100\right\}$, $T \in \big\{N, 2N, 3N\big\}$, $W_{it} = (Y_{i,t-1}',X_{it}')'\in\mathcal{R}^{4}$ with $Y_{i,t-1}\in\mathcal{R}^{2}$ and $X_{it}\overset{\mathrm{iid}}{\sim} N(0,I_2)$, $C_i\overset{\mathrm{iid}}{\sim} N(0,0.25I_2)$, $b_i \overset{\mathrm{iid}}{\sim} U(0.3,0.7)$, and
\begin{align*}
    D=(A,G)
    \mbox{ with } A=
    \left(
    \begin{array}{cc}
    1.00 & -1.75 \\
    1.50 & -2.00
    \end{array}
    \right)
    \mbox{ and }
    G=
    \left(
    \begin{array}{cc}
    1.00 & -1.50 \\
    0.50 & 1.00
    \end{array}
    \right).
\end{align*}
For $U_{it}\in\mathcal{R}^2$ in (\ref{eq: sim model}), we consider three different settings below.
\begin{enumerate}
    \item [M1.] $[\bf{Independence}]$ For each $i$, $U_{it} \overset{iid}{\sim} N(0,\Sigma_{u,i})$, where \(\Sigma_{u,i}=(\sigma_{i,jk})\) with
    $\sigma_{i,11}=\sigma_{i,22}=1$ and
    $\sigma_{i,12}=\sigma_{i,21}\sim U(0,0.5)$.
    \item [M2.]$[\bf{Weak\ Serial\ Dependence}]$ For each $i$, $U_{it}\mid \mathcal{F}_{i,t-1}\sim N(0,\Sigma_{u,it})$, where
   \begin{align*}
        \Sigma_{u,it}
        =\left\{
        \begin{array}{ll}
        \Sigma_{u,i}, & \text{for } t=1,\\
        L
        + A_u^\prime U_{i,t-1}U_{i,t-1}^\prime A_u
        + B_u^\prime \Sigma_{u,i,t-1}B_u, & \text{for } t=2,\dots,T.
        \end{array}
        \right.
    \end{align*}
    Here, \(L=(l_{jk})\in \mathcal{R}^{2\times 2}\), \(A_u=(a_{u,jk})\in\mathcal{R}^{2\times 2}\), and \(B_u=(b_{u,jk})\in\mathcal{R}^{2\times 2}\), where
    \(l_{11},l_{22} \overset{i.i.d.}{\sim}U(0.5,0.7)\), \(l_{12} = l_{21} {\sim}U(0.1,0.3)\),
    $a_{u,11},a_{u,22}\overset{i.i.d.}{\sim}U(0.1,0.2)$,
    $a_{u,12}=a_{u,21} {\sim}U(-0.1,0.1)$, $b_{u,11},b_{u,22}\overset{i.i.d.}{\sim}U(0.2,0.3)$, $b_{u,12}=b_{u,21} {\sim}U(-0.1,0.1)$, and $\rho(A_u\otimes A_u + B_u\otimes B_u)<0.99$.
    \item [M3.] $[\bf{Weak\ Cross\mbox{-}sectional\ Dependence}]$ For each $t$,
$U_t=\left(U_{1t}^\prime,\ldots,U_{Nt}^\prime\right)^\prime\overset{i.i.d.}{\sim}N(0,\Sigma_u)$,
where \(\Sigma_u=(\Sigma_{u,ij})_{i,j=1}^N\) is an
    \(2N\times 2N\) block covariance matrix with
    \[
    \Sigma_{u,ij}
    =
    \left\{
    \begin{array}{ll}
    \Sigma_{u,i}, & i=j,\\[1mm]
    c\,\rho^{|i-j|}I_2, & i\neq j,
    \end{array}
    \right.
    \qquad
    c=\min_{1\leq i\leq N}\lambda_{\min}(\Sigma_{u,i}), \qquad \mbox{and}\qquad \rho=0.3.
    \]
\end{enumerate}

\vspace{2mm}

Settings M1--M3 represent three different dependence structures for $\{U_{it}\}$. Under M1, $\{U_{it}\}$ are independent across both \(i\) and \(t\), and their covariance matrices differ across units. Under M2, $\{U_{it}\}$ remain independent across \(i\), but have the structure of conditional heteroskedasticity over \(t\). Under M3, $\{U_{it}\}$ are independent over \(t\) but exhibit weak cross-sectional dependence across \(i\), with the dependence between units \(i\) and \(j\) decreasing geometrically as the distance \(|i-j|\) increases. In the sequel, under each setting of $U_{it}$ above, we report the empirical bias, empirical standard deviation (SD), and averaged asymptotic standard deviation (AD) for each examined LS estimator over 5000 replications.

Table \ref{tab:sim b1 C11} exhibits the results of bias, SD, and AD for $\hat{C}_{11}$, $\hat{C}_{12}$, and $\hat{b}_1$, where $\hat{C}_{1j}$ is the $j$th entry of $\hat{C}_1$. Here, we only present the results for the first unit, as those for the other units are similar. From Table \ref{tab:sim b1 C11}, we find across three settings that (i) for each fixed $N$,  $\hat{C}_{11}$, $\hat{C}_{12}$, and $\hat{b}_1$ become more precise and their SD and AD values become smaller as $T$ increases; (ii) the values of SD are close to those of AD especially for large $T$, supporting the asymptotic normality result in Theorem \ref{thm: b,C normality}.

Moreover, Tables \ref{tab: sim A,G independent}, \ref{tab: sim A,G BEKK}, and \ref{tab: sim A,G CD} provide the results of bias, SD, and AD for $\hat\theta$ and $\hat\theta_{bc}$ under the settings of M1, M2, and M3 respectively, where $\theta=(d_{12},d_{13}, d_{14}, d_{21}, d_{22},d_{23}, d_{24})'$. From Tables \ref{tab: sim A,G independent}--\ref{tab: sim A,G CD}, our findings across three settings are summarized below:

\begin{enumerate}

   \item[1.] The bias of $\hat{\theta}$ decreases with the value of $T$ (for a given $N$) but not with $N$ (for a given $T$). This matches our theoretical result that the asymptotic bias of $\hat{\theta}$ has an order of $T^{-1}$ in Theorem \ref{thm: D normality}. As expected, the bias of $\hat{\theta}_{bc}$ is always smaller than that of $\hat{\theta}$, indicating the effectiveness of our bias correction method.

    \item[2.] The values of SD and AD for both $\hat{\theta}$ and $\hat{\theta}_{bc}$ are close and decrease with either $N$ or $T$, a phenomenon that is consistent with the $\sqrt{NT}$-consistency and asymptotic normality of $\hat{\theta}$ and $\hat{\theta}_{bc}$ in Theorems \ref{thm: D normality}--\ref{thm: consist bias}. Meanwhile, the values of AD for both $\hat{\theta}$ and $\hat{\theta}_{bc}$ are almost identical, in accordance with the fact that the bias correction causes no change in the asymptotic variance.
\end{enumerate}

Overall, all simulation results above illustrate that our proposed two-step LS estimation, along with its bias-correction procedure, performs well in finite samples, even in the case of weak cross-sectional dependence.

\begin{table}[!htb]
\caption{The results of $\hat C_{11}$, $\hat C_{12}$, and $\hat b_1$ for model \eqref{eq: sim model} under Settings M1--M3.}
\label{tab:sim b1 C11}
\centering
\small
\def\arraystretch{1}
\setlength{\tabcolsep}{2.6mm}
\scalebox{0.9}{%
\begin{tabular}{lllccccccccccc}
\toprule
& & & \multicolumn{3}{c}{M1} & &
\multicolumn{3}{c}{M2} & &
\multicolumn{3}{c}{M3} \\
\cmidrule{4-6}\cmidrule{8-10}\cmidrule{12-14}
$N$ & $T$ & &
$b_1$ & $C_{1,1}$ & $C_{1,2}$ & &
$b_1$ & $C_{1,1}$ & $C_{1,2}$ & &
$b_1$ & $C_{1,1}$ & $C_{1,2}$ \\
\cmidrule{1-14}
25 & 25 & Bias & -0.002 & -0.003 & 0.004 && -0.001 & 0.000 & 0.003 && 0.000 & 0.003 & 0.006 \\
& & SD & 0.115 & 0.228 & 0.222 && 0.098 & 0.175 & 0.188 && 0.114 & 0.224 & 0.226 \\
& & AD & 0.110 & 0.223 & 0.228 && 0.094 & 0.179 & 0.190 && 0.109 & 0.222 & 0.229 \\
& & & & & & & & & & & & & \\

& 50 & Bias & -0.001 & -0.002 & 0.004 && -0.001 & 0.000 & 0.000 && -0.002 & -0.002 & 0.003 \\
& & SD & 0.077 & 0.151 & 0.152 && 0.066 & 0.122 & 0.128 && 0.077 & 0.154 & 0.153 \\
& & AD & 0.075 & 0.152 & 0.154 && 0.064 & 0.122 & 0.128 && 0.075 & 0.152 & 0.153 \\
& & & & & & & & & & & & & \\

& 75 & Bias & -0.000 & 0.001 & 0.002 && -0.000 & 0.001 & -0.001 && 0.001 & 0.003 & -0.000 \\
& & SD & 0.062 & 0.123 & 0.123 && 0.054 & 0.099 & 0.102 && 0.063 & 0.122 & 0.125 \\
& & AD & 0.061 & 0.122 & 0.124 && 0.052 & 0.099 & 0.103 && 0.061 & 0.122 & 0.123 \\
& & & & & & & & & & & & & \\

50 & 50 & Bias & -0.000 & -0.003 & 0.005 && -0.011 & -0.007 & 0.003 && -0.002 & -0.001 & 0.003 \\
& & SD & 0.077 & 0.154 & 0.153 && 0.107 & 0.134 & 0.139 && 0.076 & 0.155 & 0.156 \\
& & AD & 0.075 & 0.154 & 0.157 && 0.107 & 0.134 & 0.141 && 0.075 & 0.155 & 0.157 \\
& & & & & & & & & & & & & \\

& 100 & Bias & -0.001 & 0.001 & 0.001 && -0.003 & -0.001 & 0.003 && 0.000 & -0.002 & 0.001 \\
& & SD & 0.053 & 0.108 & 0.107 && 0.073 & 0.092 & 0.096 && 0.054 & 0.107 & 0.108 \\
& & AD & 0.052 & 0.108 & 0.108 && 0.074 & 0.093 & 0.097 && 0.053 & 0.108 & 0.108 \\
& & & & & & & & & & & & & \\

& 150 & Bias & 0.000 & 0.001 & 0.001 && -0.002 & 0.000 & 0.005 && -0.001 & 0.000 & 0.001 \\
& & SD & 0.043 & 0.087 & 0.087 && 0.060 & 0.074 & 0.078 && 0.043 & 0.088 & 0.087 \\
& & AD & 0.043 & 0.087 & 0.088 && 0.060 & 0.075 & 0.078 && 0.043 & 0.087 & 0.088 \\
& & & & & & & & & & & & & \\

100 & 100 & Bias & -0.001 & 0.002 & 0.001 && -0.000 & 0.001 & 0.000 && -0.001 & 0.000 & 0.002 \\
& & SD & 0.053 & 0.103 & 0.102 && 0.045 & 0.086 & 0.089 && 0.052 & 0.102 & 0.102 \\
& & AD & 0.052 & 0.102 & 0.103 && 0.044 & 0.085 & 0.089 && 0.052 & 0.102 & 0.103 \\
& & & & & & & & & & & & & \\

& 200 & Bias & -0.000 & 0.001 & 0.002 && 0.000 & 0.001 & 0.001 && -0.001 & 0.001 & 0.002 \\
& & SD & 0.037 & 0.072 & 0.072 && 0.031 & 0.059 & 0.062 && 0.037 & 0.072 & 0.071 \\
& & AD & 0.037 & 0.072 & 0.072 && 0.031 & 0.060 & 0.062 && 0.037 & 0.072 & 0.072 \\
& & & & & & & & & & & & & \\

& 300 & Bias & -0.000 & 0.001 & 0.002 && 0.000 & -0.000 & -0.000 && -0.001 & 0.000 & 0.001 \\
& & SD & 0.030 & 0.058 & 0.058 && 0.025 & 0.049 & 0.050 && 0.030 & 0.059 & 0.059 \\
& & AD & 0.030 & 0.058 & 0.058 && 0.025 & 0.049 & 0.051 && 0.030 & 0.058 & 0.058 \\
\bottomrule
\end{tabular}}
\end{table}

\begin{table}[!htb]
\caption{The results of $\hat \theta$ and $\hat \theta_{bc}$ for model \eqref{eq: sim model} under Setting M1.}
\label{tab: sim A,G independent}
\small
\def\arraystretch{1}
\setlength{\tabcolsep}{0.9mm}
\resizebox{\textwidth}{!}{
\begin{tabular}{lllccccccccccccccc}
\toprule
& & & \multicolumn{7}{c}{$\hat \theta$} & &
\multicolumn{7}{c}{$\hat \theta_{bc}$} \\
\cmidrule{4-10}\cmidrule{12-18}
$N$ & $T$ & &
$d_{12}$ & $d_{13}$ & $d_{14}$ & $d_{21}$ & $d_{22}$ & $d_{23}$ & $d_{24}$ &
&
$d_{12}$ & $d_{13}$ & $d_{14}$ & $d_{21}$ & $d_{22}$ & $d_{23}$ & $d_{24}$ \\
\cmidrule{1-18}
25 & 25 & Bias & 0.028 & -0.049 & 0.067 & -0.032 & 0.047 & -0.025 & -0.058
& & 0.003 & -0.011 & 0.015 & -0.006 & 0.007 & -0.006 & -0.015 \\
& & SD & 0.058 & 0.094 & 0.105 & 0.069 & 0.090 & 0.084 & 0.094
& & 0.063 & 0.100 & 0.114 & 0.075 & 0.099 & 0.090 & 0.102 \\
& & AD & 0.059 & 0.096 & 0.107 & 0.072 & 0.093 & 0.089 & 0.100
& & 0.061 & 0.098 & 0.109 & 0.073 & 0.095 & 0.091 & 0.103 \\
& & & & & & & & & & & & & & & & & \\

& 50 & Bias & 0.013 & -0.024 & 0.033 & -0.014 & 0.021 & -0.012 & -0.026
& & 0.001 & -0.003 & 0.003 & -0.001 & 0.002 & -0.002 & -0.004 \\
& & SD & 0.040 & 0.063 & 0.073 & 0.047 & 0.062 & 0.058 & 0.063
& & 0.041 & 0.065 & 0.076 & 0.049 & 0.065 & 0.060 & 0.065 \\
& & AD & 0.040 & 0.065 & 0.073 & 0.049 & 0.063 & 0.059 & 0.066
& & 0.041 & 0.065 & 0.074 & 0.049 & 0.064 & 0.060 & 0.067 \\
& & & & & & & & & & & & & & & & & \\

& 75 & Bias & 0.007 & -0.015 & 0.021 & -0.008 & 0.012 & -0.008 & -0.015
& & -0.001 & -0.001 & 0.000 & 0.001 & -0.001 & -0.001 & 0.000 \\
& & SD & 0.032 & 0.052 & 0.057 & 0.039 & 0.051 & 0.047 & 0.053
& & 0.033 & 0.053 & 0.059 & 0.040 & 0.052 & 0.048 & 0.054 \\
& & AD & 0.033 & 0.052 & 0.059 & 0.040 & 0.051 & 0.047 & 0.053
& & 0.033 & 0.052 & 0.059 & 0.040 & 0.052 & 0.047 & 0.053 \\
& & & & & & & & & & & & & & & & & \\

50 & 50 & Bias & 0.013 & -0.024 & 0.036 & -0.016 & 0.023 & -0.012 & -0.026
& & 0.001 & -0.003 & 0.005 & -0.002 & 0.002 & -0.002 & -0.003 \\
& & SD & 0.029 & 0.047 & 0.052 & 0.035 & 0.045 & 0.042 & 0.046
& & 0.030 & 0.048 & 0.055 & 0.037 & 0.047 & 0.043 & 0.048 \\
& & AD & 0.029 & 0.046 & 0.052 & 0.036 & 0.046 & 0.043 & 0.048
& & 0.029 & 0.047 & 0.053 & 0.036 & 0.046 & 0.043 & 0.048 \\
& & & & & & & & & & & & & & & & & \\

& 100 & Bias & 0.006 & -0.012 & 0.017 & -0.007 & 0.010 & -0.006 & -0.013
& & -0.000 & -0.000 & 0.001 & -0.000 & 0.000 & -0.000 & -0.001 \\
& & SD & 0.020 & 0.032 & 0.037 & 0.024 & 0.031 & 0.029 & 0.032
& & 0.020 & 0.033 & 0.038 & 0.025 & 0.032 & 0.030 & 0.033 \\
& & AD & 0.020 & 0.032 & 0.036 & 0.025 & 0.032 & 0.029 & 0.032
& & 0.020 & 0.032 & 0.037 & 0.025 & 0.032 & 0.029 & 0.033 \\
& & & & & & & & & & & & & & & & & \\

& 150 & Bias & 0.004 & -0.009 & 0.012 & -0.004 & 0.006 & -0.004 & -0.008
& & -0.000 & -0.001 & 0.000 & 0.000 & -0.000 & -0.000 & 0.000 \\
& & SD & 0.016 & 0.026 & 0.030 & 0.020 & 0.026 & 0.023 & 0.026
& & 0.016 & 0.026 & 0.030 & 0.020 & 0.026 & 0.023 & 0.026 \\
& & AD & 0.016 & 0.026 & 0.030 & 0.020 & 0.026 & 0.023 & 0.026
& & 0.016 & 0.026 & 0.030 & 0.020 & 0.026 & 0.023 & 0.026 \\
& & & & & & & & & & & & & & & & & \\

100 & 100 & Bias & 0.007 & -0.013 & 0.019 & -0.008 & 0.012 & -0.006 & -0.014
& & 0.000 & -0.001 & 0.001 & -0.001 & 0.000 & -0.000 & -0.001 \\
& & SD & 0.015 & 0.023 & 0.026 & 0.018 & 0.023 & 0.021 & 0.023
& & 0.015 & 0.024 & 0.027 & 0.018 & 0.024 & 0.021 & 0.024 \\
& & AD & 0.015 & 0.023 & 0.027 & 0.018 & 0.024 & 0.021 & 0.024
& & 0.015 & 0.023 & 0.027 & 0.018 & 0.024 & 0.021 & 0.024 \\
& & & & & & & & & & & & & & & & & \\

& 200 & Bias & 0.003 & -0.007 & 0.009 & -0.004 & 0.006 & -0.003 & -0.007
& & -0.000 & -0.000 & 0.000 & -0.000 & 0.000 & -0.000 & -0.001 \\
& & SD & 0.011 & 0.016 & 0.019 & 0.013 & 0.017 & 0.015 & 0.016
& & 0.011 & 0.017 & 0.019 & 0.013 & 0.017 & 0.015 & 0.017 \\
& & AD & 0.011 & 0.016 & 0.019 & 0.013 & 0.017 & 0.015 & 0.016
& & 0.011 & 0.016 & 0.019 & 0.013 & 0.017 & 0.015 & 0.016 \\
& & & & & & & & & & & & & & & & & \\

& 300 & Bias & 0.002 & -0.004 & 0.006 & -0.003 & 0.004 & -0.002 & -0.004
& & -0.000 & -0.000 & -0.000 & 0.000 & -0.000 & -0.000 & 0.000 \\
& & SD & 0.008 & 0.013 & 0.015 & 0.010 & 0.013 & 0.012 & 0.013
& & 0.009 & 0.013 & 0.015 & 0.010 & 0.014 & 0.012 & 0.013 \\
& & AD & 0.009 & 0.013 & 0.015 & 0.010 & 0.014 & 0.012 & 0.013
& & 0.009 & 0.013 & 0.015 & 0.010 & 0.014 & 0.012 & 0.013 \\
\bottomrule
\end{tabular}}
\end{table}

\begin{table}[!htb]
\caption{The results of $\hat \theta$ and $\hat \theta_{bc}$ for model \eqref{eq: sim model} under Setting M2.}
\label{tab: sim A,G BEKK}
\small
\def\arraystretch{1}
\setlength{\tabcolsep}{0.9mm}
\resizebox{\textwidth}{!}{
\begin{tabular}{lllccccccccccccccc}
\toprule
& & & \multicolumn{7}{c}{$\hat \theta$} & &
\multicolumn{7}{c}{$\hat \theta_{bc}$} \\
\cmidrule{4-10}\cmidrule{12-18}
$N$ & $T$ & &
$d_{12}$ & $d_{13}$ & $d_{14}$ & $d_{21}$ & $d_{22}$ & $d_{23}$ & $d_{24}$ &
&
$d_{12}$ & $d_{13}$ & $d_{14}$ & $d_{21}$ & $d_{22}$ & $d_{23}$ & $d_{24}$ \\
\cmidrule{1-18}
25 & 25 & Bias & 0.023 & -0.048 & 0.065 & -0.033 & 0.044 & -0.025 & -0.052
& & 0.003 & -0.013 & 0.016 & -0.007 & 0.009 & -0.007 & -0.012 \\
& & SD & 0.052 & 0.082 & 0.093 & 0.064 & 0.082 & 0.077 & 0.086
& & 0.055 & 0.088 & 0.101 & 0.069 & 0.089 & 0.082 & 0.093 \\
& & AD & 0.054 & 0.085 & 0.095 & 0.068 & 0.086 & 0.080 & 0.091
& & 0.055 & 0.087 & 0.098 & 0.069 & 0.088 & 0.081 & 0.093 \\
& & & & & & & & & & & & & & & & & \\

& 50 & Bias & 0.009 & -0.020 & 0.031 & -0.013 & 0.017 & -0.011 & -0.022
& & -0.001 & -0.001 & 0.003 & 0.000 & -0.000 & -0.001 & -0.001 \\
& & SD & 0.036 & 0.055 & 0.065 & 0.045 & 0.058 & 0.051 & 0.060
& & 0.037 & 0.057 & 0.068 & 0.047 & 0.060 & 0.053 & 0.062 \\
& & AD & 0.037 & 0.057 & 0.065 & 0.046 & 0.059 & 0.053 & 0.060
& & 0.037 & 0.057 & 0.066 & 0.047 & 0.059 & 0.053 & 0.060 \\
& & & & & & & & & & & & & & & & & \\

& 75 & Bias & 0.006 & -0.013 & 0.021 & -0.009 & 0.012 & -0.007 & -0.015
& & -0.001 & 0.000 & 0.001 & 0.000 & 0.000 & -0.000 & -0.001 \\
& & SD & 0.030 & 0.045 & 0.052 & 0.036 & 0.046 & 0.041 & 0.046
& & 0.030 & 0.046 & 0.054 & 0.037 & 0.048 & 0.042 & 0.047 \\
& & AD & 0.030 & 0.046 & 0.052 & 0.037 & 0.047 & 0.042 & 0.048
& & 0.030 & 0.046 & 0.053 & 0.038 & 0.048 & 0.042 & 0.048 \\
& & & & & & & & & & & & & & & & & \\

50 & 50 & Bias & 0.011 & -0.021 & 0.032 & -0.012 & 0.019 & -0.010 & -0.023
& & -0.000 & -0.002 & 0.004 & -0.001 & 0.001 & -0.001 & -0.003 \\
& & SD & 0.027 & 0.040 & 0.046 & 0.033 & 0.042 & 0.037 & 0.042
& & 0.028 & 0.041 & 0.048 & 0.034 & 0.044 & 0.039 & 0.043 \\
& & AD & 0.028 & 0.041 & 0.047 & 0.034 & 0.043 & 0.038 & 0.043
& & 0.028 & 0.041 & 0.047 & 0.034 & 0.044 & 0.038 & 0.044 \\
& & & & & & & & & & & & & & & & & \\

& 100 & Bias & 0.005 & -0.011 & 0.016 & -0.005 & 0.009 & -0.005 & -0.011
& & 0.000 & -0.001 & 0.001 & 0.000 & 0.000 & -0.000 & -0.001 \\
& & SD & 0.019 & 0.028 & 0.032 & 0.023 & 0.030 & 0.026 & 0.028
& & 0.019 & 0.029 & 0.033 & 0.023 & 0.030 & 0.026 & 0.029 \\
& & AD & 0.019 & 0.028 & 0.033 & 0.023 & 0.030 & 0.026 & 0.029
& & 0.019 & 0.028 & 0.033 & 0.024 & 0.030 & 0.026 & 0.029 \\
& & & & & & & & & & & & & & & & & \\

& 150 & Bias & 0.004 & -0.007 & 0.010 & -0.004 & 0.006 & -0.004 & -0.007
& & -0.000 & -0.000 & -0.000 & -0.000 & 0.000 & -0.000 & 0.000 \\
& & SD & 0.016 & 0.022 & 0.026 & 0.019 & 0.024 & 0.021 & 0.023
& & 0.016 & 0.023 & 0.027 & 0.019 & 0.025 & 0.021 & 0.024 \\
& & AD & 0.016 & 0.023 & 0.026 & 0.019 & 0.024 & 0.021 & 0.024
& & 0.016 & 0.023 & 0.027 & 0.019 & 0.025 & 0.021 & 0.024 \\
& & & & & & & & & & & & & & & & & \\

100 & 100 & Bias & 0.004 & -0.009 & 0.013 & -0.005 & 0.007 & -0.005 & -0.010
& & -0.000 & -0.001 & 0.001 & -0.000 & 0.000 & -0.000 & -0.001 \\
& & SD & 0.012 & 0.019 & 0.021 & 0.016 & 0.020 & 0.017 & 0.019
& & 0.012 & 0.019 & 0.022 & 0.016 & 0.020 & 0.018 & 0.019 \\
& & AD & 0.012 & 0.019 & 0.022 & 0.015 & 0.020 & 0.017 & 0.020
& & 0.012 & 0.019 & 0.022 & 0.016 & 0.020 & 0.017 & 0.020 \\
& & & & & & & & & & & & & & & & & \\

& 200 & Bias & 0.002 & -0.004 & 0.007 & -0.003 & 0.004 & -0.002 & -0.004
& & -0.000 & -0.000 & 0.000 & -0.000 & 0.000 & -0.000 & 0.000 \\
& & SD & 0.009 & 0.013 & 0.015 & 0.011 & 0.014 & 0.012 & 0.013
& & 0.009 & 0.013 & 0.015 & 0.011 & 0.014 & 0.012 & 0.013 \\
& & AD & 0.009 & 0.013 & 0.015 & 0.011 & 0.014 & 0.012 & 0.014
& & 0.009 & 0.013 & 0.015 & 0.011 & 0.014 & 0.012 & 0.014 \\
& & & & & & & & & & & & & & & & & \\

& 300 & Bias & 0.001 & -0.003 & 0.004 & -0.001 & 0.002 & -0.001 & -0.003
& & -0.000 & 0.000 & -0.000 & 0.000 & -0.000 & -0.000 & 0.000 \\
& & SD & 0.007 & 0.011 & 0.012 & 0.009 & 0.011 & 0.010 & 0.011
& & 0.007 & 0.011 & 0.012 & 0.009 & 0.011 & 0.010 & 0.011 \\
& & AD & 0.007 & 0.011 & 0.012 & 0.009 & 0.011 & 0.010 & 0.011
& & 0.007 & 0.011 & 0.012 & 0.009 & 0.011 & 0.010 & 0.011 \\
\bottomrule
\end{tabular}}
\end{table}

\begin{table}[!htb]
\caption{The results of $\hat \theta$ and $\hat \theta_{bc}$ for model \eqref{eq: sim model} under Setting M3.}
\label{tab: sim A,G CD}
\small
\def\arraystretch{1}
\setlength{\tabcolsep}{0.9mm}
\resizebox{\textwidth}{!}{
\begin{tabular}{lllccccccccccccccc}
\toprule
& & & \multicolumn{7}{c}{$\hat \theta$} & &
\multicolumn{7}{c}{$\hat \theta_{bc}$} \\
\cmidrule{4-10}\cmidrule{12-18}
$N$ & $T$ & &
$d_{12}$ & $d_{13}$ & $d_{14}$ & $d_{21}$ & $d_{22}$ & $d_{23}$ & $d_{24}$ &
&
$d_{12}$ & $d_{13}$ & $d_{14}$ & $d_{21}$ & $d_{22}$ & $d_{23}$ & $d_{24}$ \\
\cmidrule{1-18}
25 & 25 & Bias & 0.026 & -0.048 & 0.067 & -0.030 & 0.045 & -0.024 & -0.052
& & 0.001 & -0.010 & 0.014 & -0.003 & 0.005 & -0.005 & -0.009 \\
& & SD & 0.057 & 0.094 & 0.108 & 0.069 & 0.089 & 0.086 & 0.096
& & 0.062 & 0.101 & 0.116 & 0.075 & 0.097 & 0.092 & 0.104 \\
& & AD & 0.059 & 0.096 & 0.107 & 0.072 & 0.093 & 0.089 & 0.101
& & 0.061 & 0.098 & 0.110 & 0.073 & 0.095 & 0.091 & 0.103 \\
& & & & & & & & & & & & & & & & & \\

& 50 & Bias & 0.011 & -0.022 & 0.034 & -0.013 & 0.019 & -0.011 & -0.025
& & -0.001 & -0.001 & 0.004 & 0.001 & -0.000 & -0.000 & -0.002 \\
& & SD & 0.040 & 0.065 & 0.073 & 0.049 & 0.063 & 0.059 & 0.064
& & 0.041 & 0.067 & 0.076 & 0.051 & 0.066 & 0.061 & 0.067 \\
& & AD & 0.040 & 0.065 & 0.073 & 0.049 & 0.064 & 0.059 & 0.066
& & 0.041 & 0.065 & 0.074 & 0.050 & 0.064 & 0.060 & 0.067 \\
& & & & & & & & & & & & & & & & & \\

& 75 & Bias & 0.008 & -0.015 & 0.022 & -0.009 & 0.013 & -0.009 & -0.016
& & -0.000 & -0.001 & 0.001 & 0.000 & -0.000 & -0.001 & -0.001 \\
& & SD & 0.032 & 0.052 & 0.059 & 0.040 & 0.052 & 0.046 & 0.051
& & 0.033 & 0.053 & 0.061 & 0.041 & 0.053 & 0.047 & 0.052 \\
& & AD & 0.033 & 0.052 & 0.059 & 0.040 & 0.051 & 0.047 & 0.053
& & 0.033 & 0.052 & 0.059 & 0.040 & 0.052 & 0.047 & 0.053 \\
& & & & & & & & & & & & & & & & & \\

50 & 50 & Bias & 0.012 & -0.024 & 0.035 & -0.014 & 0.021 & -0.012 & -0.027
& & -0.001 & -0.003 & 0.004 & -0.000 & 0.000 & -0.001 & -0.003 \\
& & SD & 0.029 & 0.046 & 0.053 & 0.035 & 0.046 & 0.042 & 0.046
& & 0.030 & 0.048 & 0.055 & 0.037 & 0.048 & 0.043 & 0.048 \\
& & AD & 0.029 & 0.046 & 0.052 & 0.036 & 0.046 & 0.043 & 0.048
& & 0.029 & 0.047 & 0.053 & 0.036 & 0.046 & 0.043 & 0.048 \\
& & & & & & & & & & & & & & & & & \\

& 100 & Bias & 0.007 & -0.013 & 0.018 & -0.007 & 0.011 & -0.007 & -0.013
& & 0.000 & -0.001 & 0.002 & -0.000 & 0.001 & -0.001 & -0.001 \\
& & SD & 0.020 & 0.032 & 0.036 & 0.025 & 0.032 & 0.029 & 0.032
& & 0.021 & 0.033 & 0.037 & 0.026 & 0.033 & 0.029 & 0.033 \\
& & AD & 0.020 & 0.032 & 0.036 & 0.025 & 0.032 & 0.029 & 0.032
& & 0.020 & 0.032 & 0.037 & 0.025 & 0.032 & 0.029 & 0.033 \\
& & & & & & & & & & & & & & & & & \\

& 150 & Bias & 0.004 & -0.008 & 0.012 & -0.004 & 0.007 & -0.004 & -0.008
& & -0.000 & -0.000 & 0.000 & 0.000 & 0.000 & -0.000 & 0.000 \\
& & SD & 0.017 & 0.026 & 0.030 & 0.020 & 0.026 & 0.023 & 0.026
& & 0.017 & 0.026 & 0.030 & 0.021 & 0.027 & 0.023 & 0.027 \\
& & AD & 0.016 & 0.026 & 0.030 & 0.020 & 0.026 & 0.023 & 0.026
& & 0.016 & 0.026 & 0.030 & 0.020 & 0.026 & 0.024 & 0.026 \\
& & & & & & & & & & & & & & & & & \\

100 & 100 & Bias & 0.007 & -0.013 & 0.019 & -0.008 & 0.011 & -0.006 & -0.013
& & 0.000 & -0.001 & 0.001 & -0.000 & -0.000 & -0.000 & -0.000 \\
& & SD & 0.015 & 0.023 & 0.027 & 0.018 & 0.023 & 0.021 & 0.024
& & 0.015 & 0.023 & 0.027 & 0.019 & 0.024 & 0.021 & 0.024 \\
& & AD & 0.015 & 0.023 & 0.027 & 0.018 & 0.024 & 0.021 & 0.024
& & 0.015 & 0.023 & 0.027 & 0.018 & 0.024 & 0.021 & 0.024 \\
& & & & & & & & & & & & & & & & & \\

& 200 & Bias & 0.003 & -0.006 & 0.010 & -0.004 & 0.005 & -0.003 & -0.007
& & -0.000 & -0.000 & 0.000 & 0.000 & -0.000 & 0.000 & -0.000 \\
& & SD & 0.011 & 0.016 & 0.019 & 0.013 & 0.017 & 0.015 & 0.016
& & 0.011 & 0.017 & 0.019 & 0.013 & 0.017 & 0.015 & 0.016 \\
& & AD & 0.011 & 0.016 & 0.019 & 0.013 & 0.017 & 0.015 & 0.016
& & 0.011 & 0.016 & 0.019 & 0.013 & 0.017 & 0.015 & 0.016 \\
& & & & & & & & & & & & & & & & & \\

& 300 & Bias & 0.002 & -0.004 & 0.007 & -0.002 & 0.004 & -0.002 & -0.005
& & -0.000 & 0.000 & 0.000 & 0.000 & -0.000 & 0.000 & -0.000 \\
& & SD & 0.009 & 0.013 & 0.015 & 0.011 & 0.014 & 0.012 & 0.013
& & 0.009 & 0.013 & 0.015 & 0.011 & 0.014 & 0.012 & 0.013 \\
& & AD & 0.009 & 0.013 & 0.015 & 0.010 & 0.014 & 0.012 & 0.013
& & 0.009 & 0.013 & 0.015 & 0.010 & 0.014 & 0.012 & 0.013 \\
\bottomrule
\end{tabular}}
\end{table}

\subsection{Simulation for Pooling Test}
We next examine the finite sample performance of the pooling test $Q$ in \eqref{eq: Q test}. As before, we generate 5000 replications from model \eqref{eq: sim model}, where all settings remain the same, except that $b_i$ is chosen according to the following three designs:
\begin{enumerate}
    \item [B1.] $[\bf{Homogeneity}]$ $b_i = 0.5$ for all $i$;
    \item [B2.] $[\bf{Half\ Heterogeneity}]$ $b_i = 0.5$ for $i=1,\dots,\lfloor N/2 \rfloor$ and $b_i\overset{iid}{\sim} N(0.5,0.04)$ for $i =\lfloor N/2 \rfloor+1,\dots, N$;
     \item [B3.] $[\bf{Quarter\ Heterogeneity}]$ $b_i = 0.5$ for $i=1,\dots,\lfloor 3N/4 \rfloor$ and $b_i\overset{iid}{\sim} N(0.5,0.04)$ for $i =\lfloor 3N/4 \rfloor+1,\dots, N$.
\end{enumerate}
Design B1 corresponds to the null hypothesis of homogeneous exposure parameters and is therefore used to evaluate the empirical size of $Q$. Design B2 represents a subset form of heterogeneity, in which half of the units share the same exposure parameter and the remaining units have randomly varying exposure parameters. Design B3 has a similar setup in which a quarter of the units have randomly varying exposure parameters while the others remain the same. Designs B2 and B3 are used to examine the empirical power of $Q$ under different proportions of heterogeneous units.

At the significance level $\alpha = 5\%$, Table \ref{tab: sim test} reports the sizes and power of $Q$ under different configurations, including Settings M1–M3 and Designs B1–B3. From this table, we have the following findings:
\begin{enumerate}
    \item[1.] Under the null hypothesis (Design B1), the size of $Q$ is generally close to the nominal level across Settings M1--M3.

    \item[2.] Under two alternative hypotheses (Designs B2 and B3), the power of $Q$ increases rapidly with $T$ for a fixed $N$, regardless of the disturbance settings of M1--M3. Meanwhile, $Q$ is more powerful in detecting half heterogeneity under Design B2 than in detecting quarter heterogeneity under Design B3, but this difference in power diminishes as the values of $N$ or $T$ increase.
   
\end{enumerate}

In sum, the aforementioned simulation results demonstrate that $Q$ has a desirable performance in detecting exposure heterogeneity with different proportions of heterogeneous units.

\begin{table}[htb]
\caption{Sizes and power ($\times100$) of $Q$ under different configurations of Settings M1--M3 and Designs B1--B3.}
\label{tab: sim test}
\centering
\small
\def\arraystretch{1}
\setlength{\tabcolsep}{3.7mm}
\begin{tabular}{ccccc cccc cccc}
\toprule
\multicolumn{2}{c}{} &
\multicolumn{3}{c}{$M1$} &
\multicolumn{1}{c}{} &
\multicolumn{3}{c}{$M2$} &
\multicolumn{1}{c}{} &
\multicolumn{3}{c}{$M3$} \\
\cmidrule{3-5} \cmidrule{7-9} \cmidrule{11-13}
$N$ & $T$ &
$B1$ & $B2$ & $B3$ &&
$B1$ & $B2$ & $B3$ &&
$B1$ & $B2$ & $B3$ \\
\cmidrule{1-13}
25  & 25  & 3.7 & 35.1 & 15.6 && 3.2 & 33.3 & 19.1 && 3.3 & 34.7 & 14.1 \\
    & 50  & 4.4 & 91.3 & 57.5 && 4.2 & 90.9 & 73.0 && 4.7 & 91.9 & 57.7 \\
    & 75  & 4.7 & 99.7 & 88.4 && 4.5 & 99.8 & 96.5 && 4.6 & 99.7 & 88.2 \\\\
50  & 50  & 4.3 & 99.6 & 85.8 && 4.4 & 98.6 & 87.2 && 5.1 & 99.8 & 84.6 \\
    & 100 & 4.7 & 100 & 100 && 5.0 & 100 & 100 && 5.0 & 100 & 100 \\
    & 150 & 4.9 & 100 & 100 && 5.0 & 100 & 100 && 4.8 & 100 & 100 \\\\
100 & 100 & 5.4 & 100 & 100 && 5.1 & 100 & 100 && 5.3 & 100 & 100 \\
    & 200 & 5.4 & 100 & 100 && 4.8 & 100 & 100 && 5.1 & 100 & 100 \\
    & 300 & 5.3 & 100 & 100 && 4.7 & 100 & 100 && 4.8 & 100 & 100 \\
\bottomrule
\end{tabular}
\end{table}

\section{Empirical Applications} \label{sec: empirical study}
\subsection{Application to Housing Market Data}

In this subsection, we apply model (\ref{eq: main model}) to study the quarterly nominal house price index and rent price index for 20 countries over the period from 2007Q1 to 2024Q4, where the data are obtained from the OECD dataset (\url{https://data.oecd.org/}). For each country \(i\) at time \(t\), we denote \(HP_{it}\) and \(RP_{it}\) as the house price index and rent price index, respectively, and then compute their growth rates (in percentage):
\begin{align*}
    &HP_{it}^\dagger = \frac{HP_{it} - HP_{i,t-1}} {HP_{i,t-1}}\times 100, & RP_{it}^\dagger = \frac{RP_{it} - RP_{i,t-1}} {RP_{i,t-1}}\times 100,
\end{align*}
for $i=1,\dots, N$ and $t=1,\dots, T$ with $N=20$ and $T=70$. To reduce the cross-sectional dependence, we follow \cite{bond2010capital} to remove the contemporaneous cross-sectional averages by defining
 $\widetilde{HP}_{it} = {HP}_{it}^\dagger - N^{-1}\sum_{j=1}^N {HP}_{jt}^\dagger$ and $\widetilde{RP}_{it} = RP_{it}^\dagger - N^{-1}\sum_{j=1}^N RP_{jt}^\dagger$, where these cross-sectional averages could be roughly viewed as common factors that cause cross-sectional dependence. To analyze $\widetilde{HP}_{it}$ and $\widetilde{RP}_{it}$ jointly, we consider four exogenous variables: population (POP), employment rate (ER), consumer price index (CPI), and real gross domestic product (GDP).
We apply the same transformation and cross-sectional demean procedure to these exogenous variables and obtain $\widetilde{POP}_{it}$, $\widetilde{ER}_{it}$, $\widetilde{CPI}_{it}$, and $\widetilde{GDP}_{it}$.

\begin{figure}[htb]
\centering
\caption{Histogram of $\hat b_i$ for model \eqref{eq: House model}. \label{fig:b house}}
\includegraphics[width=3.4in]{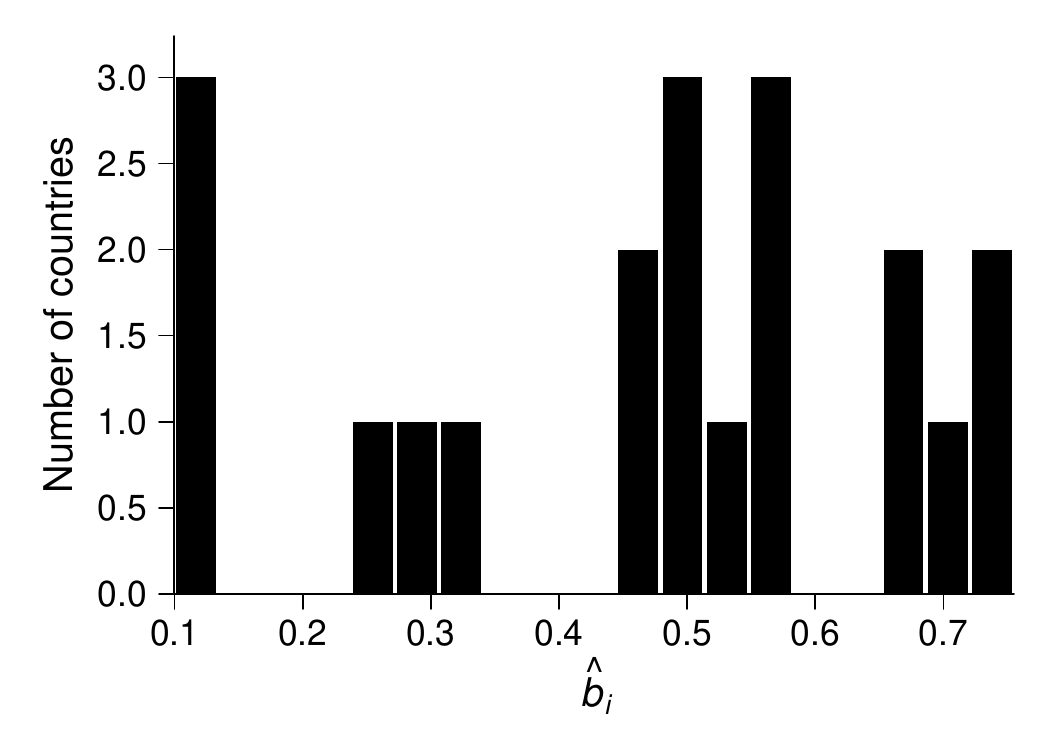}
\end{figure}

Next, we investigate $\widetilde{HP}_{it}$ and $\widetilde{RP}_{it}$ using the following semi-homogeneous PVAR model:
\begin{align}\label{eq: House model}
    \begin{pmatrix}
    \widetilde{HP}_{it} \\
    \widetilde{RP}_{it}
    \end{pmatrix}= C_i + b_i D \Big( \widetilde{HP}_{i,t-1},\widetilde{RP}_{i,t-1},\widetilde{POP}_{it}, \widetilde{ER}_{it},\widetilde{CPI}_{it},\widetilde{GDP}_{it}\Big)^\prime + U_{it}.
\end{align}
Table \ref{tab: house model bi} reports the LS estimator of $b_i$ (i.e., $\hat{b}_i$) together with its asymptotic standard deviation and the sign of $b_i$ for model (\ref{eq: House model}). Hereafter, a parameter has a positive sign (`$+$'), a negative sign (`$-$'), or a zero sign (`$0$'), when it is significantly positive, significantly negative, or insignificant, respectively, at the level of 10\%. From this table, we find that except for SVK, COL, LUX, and SVN, all other countries have a positive $b_i$, indicating that $\widetilde{HP}_{it}$ or $\widetilde{RP}_{it}$ tends to respond positively to
shocks from all endogenous variables and exogenous variables. Moreover, when applying the pooling test $Q$ to model (\ref{eq: House model}), we obtain $Q=3.18$ with a $p$-value below $0.001$, providing strong evidence against the null hypothesis of homogeneous $b_i$. In addition, the histogram of $\hat{b}_i$ in Fig\,\ref{fig:b house} exhibits multiple modes, so the heterogeneity of $b_i$ detected by $Q$ most likely has no central tendency.

\begin{table}[htb]
    \caption{The LS estimator of \(b_i\) together with its asymptotic standard deviation (in parentheses) and the sign of $b_i$ for model \eqref{eq: House model}.}
    \label{tab: house model bi}
    \centering
    \small
    \def\arraystretch{1.5}
    \setlength{\tabcolsep}{0.7mm}
    \begin{tabular}{cccc c cccc}
    \toprule
    & & \multicolumn{2}{c}{$b_i$} & & & &
    \multicolumn{2}{c}{$b_i$} \\
    \cmidrule{3-4}\cmidrule{8-9}
    Country $i$ & Abbreviation & \(\hat{b}_i\) & Sign
    && Country $i$ & Abbreviation & \(\hat{b}_i\) & Sign \\
    \hline
    Ireland        & IRL & \(0.755_{(0.078)}\) & +
    && Italy          & ITA & \(0.504_{(0.109)}\) & + \\
    France         & FRA & \(0.755_{(0.080)}\) & +
    && Sweden         & SWE & \(0.496_{(0.118)}\) & + \\
    United Kingdom & GBR & \(0.686_{(0.089)}\) & +
    && Hungary        & HUN & \(0.465_{(0.146)}\) & + \\
    Finland        & FIN & \(0.658_{(0.125)}\) & +
    && Netherlands    & NLD & \(0.451_{(0.158)}\) & + \\
    United States  & USA & \(0.653_{(0.085)}\) & +
    && Poland         & POL & \(0.307_{(0.173)}\) & + \\
    Norway         & NOR & \(0.574_{(0.134)}\) & +
    && Austria        & AUT & \(0.293_{(0.122)}\) & + \\
    Greece         & GRC & \(0.573_{(0.132)}\) & +
    && Slovakia       & SVK & \(0.248_{(0.192)}\) & 0 \\
    Spain          & ESP & \(0.559_{(0.103)}\) & +
    && Colombia       & COL & \(0.126_{(0.159)}\) & 0 \\
    Belgium        & BEL & \(0.528_{(0.123)}\) & +
    && Luxembourg     & LUX & \(0.104_{(0.172)}\) & 0 \\
    Portugal       & PRT & \(0.513_{(0.126)}\) & +
    && Slovenia       & SVN & \(0.100_{(0.116)}\) & 0 \\
    \bottomrule
    \end{tabular}
\end{table}

Moreover, we present the results of the bias-corrected LS estimation of $D$ in panel (a) of Table \ref{tab: House model D}, from which we find some insignificant parameters of $D$.
Therefore, we remove those insignificant parameters (as well as the data of SVK, COL, LUX, and SVN with a zero sign of $b_i$) to form a simplified model (\ref{eq: House model}) and follow Remark \ref{remark_1} to obtain
its bias-corrected LS estimator of $D$ in panel (b) of Table \ref{tab: House model D}.
From the results of this simplified model, we have a clear observation that $\widetilde{POP}_{it}$ is not informative to explain both $\widetilde{HP}_{it}$ and $\widetilde{RP}_{it}$, after controlling other variables.

\begin{table}[htb]
\caption{The bias-corrected LS estimator of \(D \,(=(A, G))\) together with its asymptotic standard deviation (in parentheses) for model \eqref{eq: House model}.}
\label{tab: House model D}
\centering
\small
\def\arraystretch{1.1}
\setlength{\tabcolsep}{4.7mm}
\begin{tabular}{@{}cc c cccc@{}}
\toprule
\multicolumn{2}{c}{$\hat A_{bc}$}
&& \multicolumn{4}{c}{$\hat G_{bc}$} \\
\midrule
\multicolumn{7}{c}{\textit{(a) Full Model}} \\
\addlinespace[5pt]
\(1.000\) & \(0.320_{(0.134)}\)
&& \(-0.131_{(0.429)}\) & \(0.237_{(0.080)}\) & \(0.032_{(0.112)}\) & \(0.100_{(0.052)}\) \\
\(0.066_{(0.024)}\) & \(1.190_{(0.120)}\)
&& \(-0.080_{(0.236)}\) & \(0.025_{(0.044)}\) & \(0.149_{(0.059)}\) & \(0.006_{(0.023)}\) \\
\addlinespace[10pt]
\multicolumn{7}{c}{\textit{(b) Simplified Model}} \\
\addlinespace[5pt]
\(1.000\) & \(0.295_{(0.135)}\)
&& \(0\) & \(0.193_{(0.075)}\) & \(0\) & \(0.078_{(0.047)}\) \\
\(0.069_{(0.024)}\) & \(1.128_{(0.118)}\)
&& \(0\) & \(0\) & \(0.149_{(0.061)}\) & \(0\) \\
\bottomrule
\end{tabular}
\end{table}

\begin{figure}[!htb]
\centering
\caption{Impulse response function based on model \eqref{eq: House model} at different steps.\label{fig:IRF_House}}
\includegraphics[width=5in]{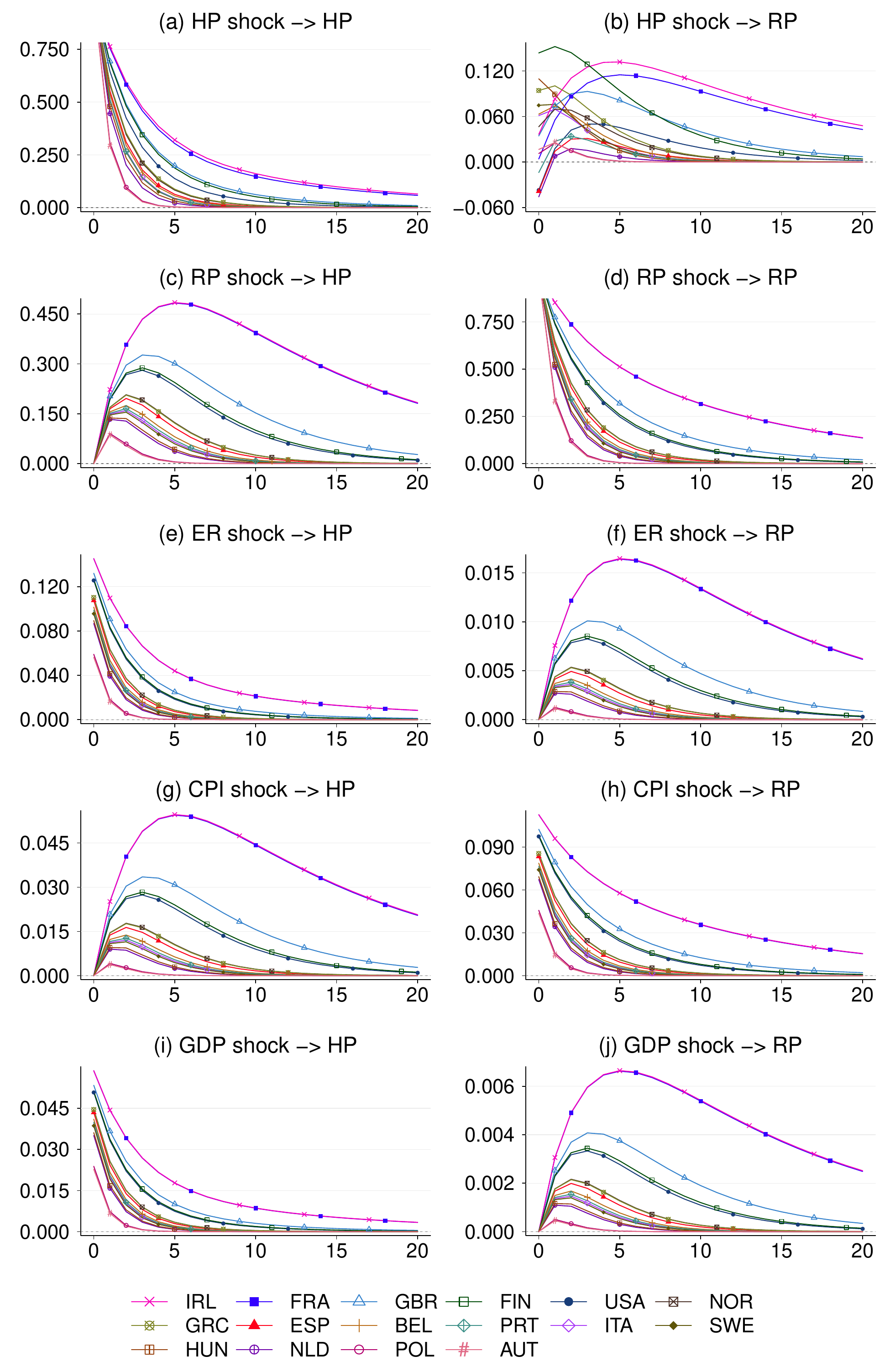}
\end{figure}

In the end, Fig\,\ref{fig:IRF_House} plots the impulse response function (in terms of growth rate) based on the simplified model \eqref{eq: House model}, where both HP and RP have no response to the POP shock as both the $(1,1)$-th and $(2,1)$-th entries of $\hat{G}_{bc}$ are zeros. From Fig\,\ref{fig:IRF_House}, we have the following interesting findings:

\begin{enumerate}
   \item In panels (a) and (d), HP and RP both respond
   to their own shocks in a common manner: All responses are positive and decay toward zero among all countries. This common mechanism is consistent with evidence on the momentum or persistence in HP and RP (\citealp{case1989efficiency}; \citealp{engsted2015predicting}). Although each response function has a common decaying trend, its persistence level (or decaying rate) varies across countries. For example, after four quarters (i.e., at step 5), the response of HP (or RP) to its own shock is $0.37$ (or $0.57$) for France, whereas it is only $0.09$ (or $0.14$) for Belgium. Indeed, for all considered countries, their persistence levels in response are largely ordered according to their corresponding values of $\hat{b}_i$, with Ireland (or Austria) having the largest (or smallest) persistence level.

    %With the two responses normalized to the same impact, the house price response is larger in subsequent quarters and more persistent. A similar contrast in persistence has been documented across U.S.\ metropolitan areas \citep{kishor2015factors}.

      \item In panels (b) and (c), HP and RP respond always positively to each other's shock from the first quarter onward, and each response, after reaching a peak at a certain step, decays to zero. The positive response is consistent with the fact that higher HPs are correlated to higher equilibrium RPs (\citealp{poterba1984tax}). In panel (b), higher HPs make it more difficult for some households to purchase a home, thereby shifting demand toward the rental market and exerting upward pressure on RPs (\citealp{arioli2023rent}); on the other hand, the delay in reaching peak values is probably due to staggered lease renewals and rent reviews, so the most significant impact of HP shock on RP tends to occur several steps later (\citealp{arioli2023rent}). In panel (c), the positive response of HP to an RP shock reflects the households’ willingness to pay more to buy a house when they expect rents to keep rising (\citealp{sinai2005owner}), while the response peaks later because sellers may gradually raise their prices to stay near the market average (\citealp{guren2018house}). Within the detected common momentum pattern, all countries display evident heterogeneity in the persistence level and peak timing (mostly controlled by the values of $\hat{b}_i$). For instance, Ireland has the largest $\hat{b}_i$, with responses in panels (b) and (c) peaking five quarters after the shock and then declining gradually. Conversely, Austria, which has the smallest $\hat{b}_i$, shows responses that peak after just one quarter and then diminish rapidly.

    \item In panels (e), (f), (i), and (j), HP and RP respond positively to ER and GDP shocks across countries. This aligns with the understanding that stronger local labor demand elevates both HPs and RPs (\citealp{hilber2026rise}) and that sustained income growth boosts housing demand, leading to increases in both HPs and RPs (\citealp{sommer2018implications}; \citealp{kaplan2020housing}). Note that, in panels (f) and (j), the RP responses to ER and GDP shocks, respectively, are smaller than the corresponding HP responses. Across countries, the RP responses peak at one to five steps, consistent with the gradual adjustment of rents caused by staggered lease renewals and rent reviews. In panels (g) and (h), HP and RP also respond positively to CPI shocks across countries, since inflation directly raises HPs and RPs in nominal terms (\citealp{fama1977asset}; \citealp{brunnermeier2008money}).  As before, the values of $\hat{b}_i$ primarily determine the persistence level and the timing of the peaks in panels (e)--(j) across all countries.

\end{enumerate}

Overall, based on the impulse response function analysis from \eqref{eq: House model}, we observe a common underlying momentum mechanism in the responses of HP and RP to both endogenous and exogenous shocks for all examined countries, with heterogeneity in the intensities or patterns of these responses controlled mainly by the values of $\hat{b}_i$.

\subsection{Application to Retail Data}
In this subsection, we investigate weekly sales volume (SV) and gross margin (GM) across 21 product categories at Dominick's Finer Foods, using data from the James M. Kilts Center at the University of Chicago Booth School of Business (\url{https://www.chicagobooth.edu/research/kilts/research-data/dominicks/}). To relieve the missing data issue, we use the sample covering weeks from November 19, 1992, to November 17, 1993. For each category $i$ in week $t$, we let $SV_{it}$ denote its total SV, $GM_{it}$ denote its GM (defined as total gross profit divided by total sales revenue), $PR_{it}$ denote its proportion of product records with price reduction (PR), and $BB_{it}$ denote its proportion of product records with bonus buy (BB). Then, in order to ensure stationarity and a comparable scale range, we transform the data into growth (or growth rate for SV only) as follows:
\begin{align*}
    \widetilde{SV}_{it}
        &= \frac{SV_{it}-SV_{i,t-1}}{SV_{i,t-1}}, &
    \widetilde{GM}_{it}
        &= GM_{it}-GM_{i,t-1}, \\
    \widetilde{PR}_{it}
        &= PR_{it}-PR_{i,t-1}, &
    \widetilde{BB}_{it}
        &= BB_{it}-BB_{i,t-1},
\end{align*}
for $i=1,\dots, N$ and $t=1,\dots, T$ with $N=21$ and $T=50$.

\begin{figure}[htb]
\centering
\caption{Histogram of $\hat b_i$ for model \eqref{eq: retail model}. \label{fig:b retail}}
\includegraphics[width=3.4in]{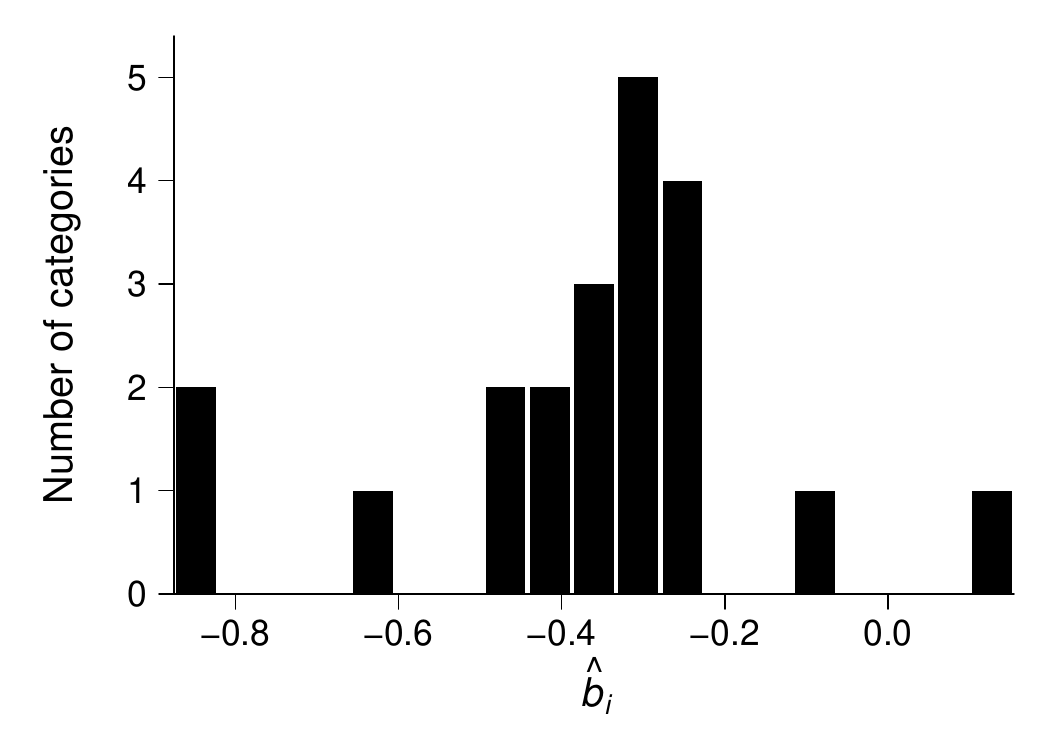}
\end{figure}

Next, we take $\widetilde{PR}_{it}$ and $\widetilde{BB}_{it}$ as two important exogenous variables to explore the behaviors of $\widetilde{SV}_{it}$ and $\widetilde{GM}_{it}$ via the following semi-homogeneous PVAR model:
\begin{align}\label{eq: retail model}
    \begin{pmatrix}
        \widetilde{SV}_{it} \\
        \widetilde{GM}_{it}
    \end{pmatrix}
    &=
    C_i + b_i D
    \Big(
        \widetilde{SV}_{i,t-1},
        \widetilde{GM}_{i,t-1},
        \widetilde{PR}_{it},
        \widetilde{BB}_{it}
    \Big)^\prime + U_{it}.
\end{align}
Table \ref{tab: retail bi} reports the LS estimator of $b_i$ and its sign for model \eqref{eq: retail model}. Its results show that, except for the categories of SNA and CSO, all $b_i$ are significantly negative. Moreover, the pooling
test yields $Q=1.66$ with a $p$-value of $0.048$, providing marginal evidence to reject
the null hypothesis of homogeneous exposure parameters at the 5\% level.
In addition, Fig\,\ref{fig:b retail} provides the histogram of $\hat{b}_i$, from which no clear indication of central tendency can be discerned.
For the parameter matrix $D$ in model (\ref{eq: retail model}), Table \ref{tab: retail D bc} reports its bias-corrected LS estimators in both full and simplified versions, where the simplified version is computed after removing the data of SNA and CSO that have a zero sign of $b_i$. The results of Table \ref{tab: retail D bc} indicate that all  lagged endogenous variables and exogenous variables are informative in explaining $\widetilde{SV}_{it}$ and $\widetilde{GM}_{it}$.

\begin{table}[htb]
    \caption{The LS estimator of \(b_i\) together with its asymptotic standard deviation (in parentheses) and the sign of \(b_i\) for model \eqref{eq: retail model}.}
    \label{tab: retail bi}
    \centering
    \small
    \def\arraystretch{1.5}
    \setlength{\tabcolsep}{0.1mm}
    \begin{tabular}{cccc c cccc}
    \toprule
    & & \multicolumn{2}{c}{$b_i$} & & & &
    \multicolumn{2}{c}{$b_i$} \\
    \cmidrule{3-4}\cmidrule{8-9}
    Category $i$ & Abbreviation & \(\hat b_i\) & Sign
    && Category $i$ & Abbreviation & \(\hat b_i\) & Sign \\
    \hline
    Crackers          & CRA & \(-0.875_{(0.202)}\) & \(-\)
    && Bath Soap         & BAT & \(-0.319_{(0.135)}\) & \(-\) \\
    Front-End Candies & FEC & \(-0.835_{(0.206)}\) & \(-\)
    && Cheeses           & CHE & \(-0.314_{(0.147)}\) & \(-\) \\
    Bottled Juices    & BJC & \(-0.631_{(0.131)}\) & \(-\)
    && Cigarettes        & CIG & \(-0.304_{(0.141)}\) & \(-\) \\
    Toothpastes       & TPA & \(-0.483_{(0.166)}\) & \(-\)
    && Grooming Products & GRO & \(-0.291_{(0.169)}\) & \(-\) \\
    Dish Detergent    & DID & \(-0.481_{(0.110)}\) & \(-\)
    && Toothbrushes      & TBR & \(-0.276_{(0.129)}\) & \(-\) \\
    Analgesics        & ANA & \(-0.403_{(0.111)}\) & \(-\)
    && Shampoos          & SHA & \(-0.260_{(0.060)}\) & \(-\) \\
    Laundry Detergents & LND & \(-0.400_{(0.208)}\) & \(-\)
    && Oatmeal           & OAT & \(-0.248_{(0.078)}\) & \(-\) \\
    Beer              & BER & \(-0.374_{(0.176)}\) & \(-\)
    && Frozen Dinners    & FRD & \(-0.233_{(0.127)}\) & \(-\) \\
    Fabric Softeners  & FSF & \(-0.351_{(0.130)}\) & \(-\)
    && Snack Crackers    & SNA & \(-0.108_{(0.207)}\) & \(0\) \\
    Soaps             & SOA & \(-0.340_{(0.173)}\) & \(-\)
    && Canned Soup       & CSO & \(0.154_{(0.285)}\)  & \(0\)  \\
    Frozen Juices     & FRJ & \(-0.326_{(0.163)}\) & \(-\)
    &&                   &     &                    &       \\
    \bottomrule
    \end{tabular}
\end{table}

\begin{table}[htb]
    \caption{The bias-corrected LS estimator of \(D \,(=(A, G))\) together with its asymptotic standard deviation (in parentheses) for model \eqref{eq: retail model}.}
    \label{tab: retail D bc}
    \centering
    \small
    \def\arraystretch{1.1}
    \setlength{\tabcolsep}{11mm}
    \begin{tabular}{@{}cc c cc@{}}
    \toprule
    \multicolumn{2}{c}{$\hat A_{bc}$}
    && \multicolumn{2}{c}{$\hat G_{bc}$} \\
    \midrule
    \multicolumn{5}{c}{\textit{(a) Full Model}} \\
    \addlinespace[5pt]
    \(1.000\) & \(1.230_{(0.574)}\)
    && \(-5.050_{(1.040)}\) & \(-1.236_{(0.573)}\) \\
    \(-0.089_{(0.031)}\) & \(0.548_{(0.207)}\)
    && \(1.630_{(0.293)}\) & \(0.359_{(0.096)}\) \\
    \addlinespace[10pt]
    \multicolumn{5}{c}{\textit{(b) Simplified Model}} \\
    \addlinespace[5pt]
    \(1.000\) & \(1.180_{(0.503)}\)
    && \(-5.150_{(1.036)}\) & \(-1.277_{(0.558)}\) \\
    \(-0.089_{(0.030)}\) & \(0.554_{(0.209)}\)
    && \(1.581_{(0.287)}\) & \(0.360_{(0.096)}\) \\
    \bottomrule
    \end{tabular}
\end{table}

\begin{figure}[!htb]
\centering
\caption{Impulse response function based on model \eqref{eq: retail model} at different steps. \label{fig:IRF retail}}
\includegraphics[width=5in]{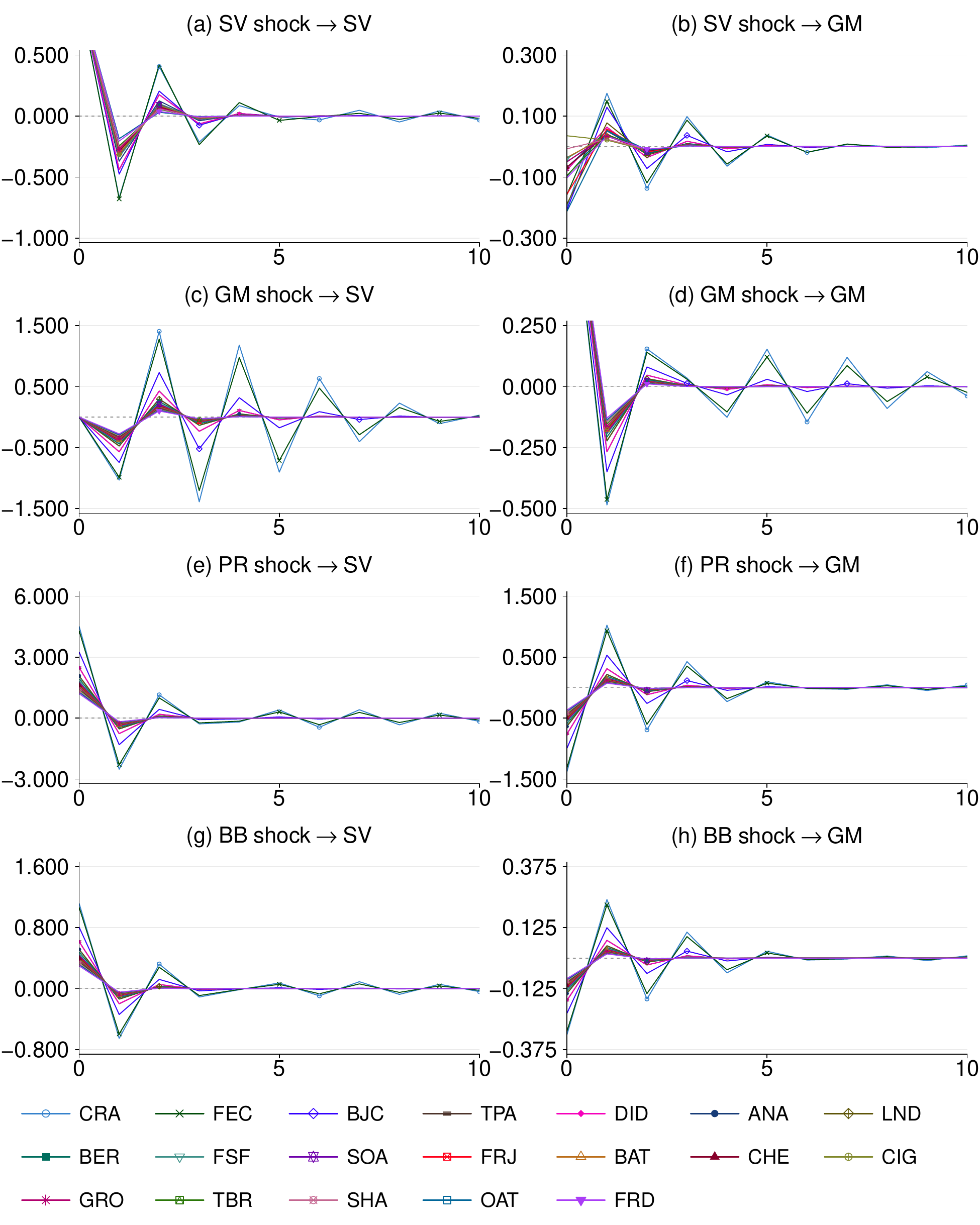}
\end{figure}

Based on the simplified model \eqref{eq: retail model}, Fig\,\ref{fig:IRF retail} plots the impulse response function (in terms of growth or growth rate). From this figure, we can reach the following findings:

\begin{enumerate}
   \item In panels (a) and (d), both responses of SV and GM to their own shocks exhibit a common weekly reversal pattern that has a diminishing amplitude over steps across all 19 categories. The reversal in SV aligns with households buying less after a larger purchase (\citealp{briesch2013category}). The reversal in GM is consistent with evidence that retail prices adjust after markups move away from their usual levels, thereby restoring both markups and GM toward their normal ranges (\citealp{eichenbaum2011reference}). Although each response function has a common reversal mechanism, its magnitude and persistence level vary across categories: The oscillations generally persist longer in categories with larger values of $\lvert\hat{b}_i\rvert$. For instance, after four weeks (i.e., at step 5), the response of SV (or GM) to its own shock is $0.085$ (or $-0.126$) for crackers (CRA), while it is below $0.001$ in absolute value for oatmeal (OAT).

    \item In panel (b), GM responds negatively to the SV shock at step 0, in most categories. This contemporaneous response supports evidence obtained from the same Dominick's data that retail margins tend to be lower during category-specific demand peaks (\citealp{chevalier2003why}). In panel (c), SV responds negatively to the GM shock at step 1. As higher margins reflect higher retail prices, this response is consistent with field experiments at Dominick's data, showing that increases in regular prices tend to reduce SV (\citealp{hoch1994edlp}). Clearly, the oscillation intensities vary across categories in both panels (b) and (c), and they can be largely ordered according to the values of $|\hat{b}_i|$.

  \item In panels (e) and (g), SV responds positively to either PR or BB shock in all 19 categories at step 0, in accordance with the fact that price promotions boost SV in the short run (\citealp{nijs2001category}). However, SV responses to those shocks turn negative at step 1, suggesting that the promotion pulled some demand forward to the previous week (\citealp{fok2006hierarchical}). In panels (f) and (h), GM responds negatively (or positively) to either PR or BB shock in all 19 categories at step 0 or (step 1). This is not unexpected, since promotional discounts tend to lower gross margins initially, but as a tradeoff, retailers attract shoppers to boost margins afterward \citep{chevalier2003why}. Although the responses vary in magnitude across categories in panels (e)--(h), they almost diminish at step 10. This supports the finding in \cite{nijs2001category} that the effects of price promotions on category demand dissipate after about ten weeks on average.

\end{enumerate}

In sum, our impulse response function analysis based on model \eqref{eq: retail model} reveals a common underlying reversal mechanism in the responses of SV and GM to all shocks, where the values of $\hat{b}_i$
primarily determine the heterogeneity in oscillation intensities of responses across all categories.

\section{Conclusions} \label{sec: conclusion}

In this paper, we propose a new semi-homogeneous PVAR model, in which the slope coefficient matrices share a homogeneous matrix structure but differ through heterogeneous exposure parameters.
Due to this semi-homogeneous structure, our model is able to capture the co-existence
of commonality and heterogeneity across all units. In terms of statistical inference, we develop a two-step LS learning procedure to estimate the heterogeneous exposure parameters and the homogeneous matrix, and establish the consistency and asymptotic normality of the proposed LS estimators when both $N$ and $T$ are allowed to diverge at the same rate. Particularly, to remove the asymptotic bias of the LS estimator of the homogeneous matrix, we give a bias-correction procedure and justify its validity. Moreover, we propose a pooling test for determining whether the exposure parameters are homogeneous and derive its limiting distributions under the null hypothesis and local alternatives. Simulations demonstrate that the proposed LS estimators, bias correction method, and pooling test perform well in finite samples when model disturbances are independent, weakly serially dependent, and weakly cross-sectionally dependent.

In terms of real applications, we employ the semi-homogeneous PVAR model to study housing market data and retail data, revealing the co-existence of commonality and heterogeneity in these data. On the one hand, in the housing market application, the growth rates of house price and rent price respond positively to all shocks; however, this common momentum mechanism is accompanied by the heterogeneity in the persistence or the peak timing of those responses, which is primarily determined by the values of heterogeneous exposure parameters. On the other hand, in the retail application, a common reversal mechanism is identified, with the growth rates of sales volume and gross margin exhibiting an oscillating response pattern to all shocks.
This reversal mechanism also exhibits heterogeneity in the oscillation intensities, largely reflected by the values of heterogeneous exposure parameters.

Naturally, the concept of the semi-homogeneity can be useful in many other contexts. For example, one can extend the semi-homogeneous PVAR model to capture cross-unit dynamic interdependence, as specified below:
\begin{align*}
    Y_{it}=C_i+\sum_{j=1}^{N}b_{ij}AY_{j,t-1}+U_{it}.
\end{align*}
However, the above model involves $N^2$ unknown exposure parameters $b_{ij}$, requiring a reduction in its complexity through approaches such as Bayesian priors (\citealp{korobilis2016prior}; \citealp{huber2023bayesian}), low-rank (\citealp{pu2025reduced}; \citealp{moon2026nuclear}), network (\citealp{zhu2017network}; \citealp{barigozzi2025factor}) or other regularization techniques.
We leave this intriguing topic for future research.

\appendix
\section{Expressions for Bias Correction}\label{Append: notation}

This appendix offers the expressions of the estimators of $\Delta_{l}$ (for $l=1,\ldots, 7$). For $\Delta_{1}$, $\Delta_{2}$, $\Delta_{5}$, and $\Delta_{6}$, their estimators are derived using the HAC method as follows:
\begin{align*}
      &\hat \Delta_{1} = - \frac{1}{N} \sum_{i = 1}^N \hat b_i \hat{\Delta}_{1i},\,\,\,\,\,\,\hat \Delta_2 = - \frac{1}{N} \sum_{i = 1}^N \hat b_i \hat{\Delta}_{2i}\hat \Pi_{i,W^2} \hat D^\prime,\\
      &\hat \Delta_5 = - \frac{1}{N} \sum_{i = 1}^N \hat b_i \hat{\Delta}_{5i},
      \,\,\,\,\,\,\hat \Delta_6 = -\frac{1}{N} \sum_{i = 1}^N \hat b_i \hat \Pi_{i,W} \hat{\Delta}_{6i},
\end{align*}
where
\begin{align}\label{eq: def hat Delta li}
    \hat{\Delta}_{li}=\hat \Delta_{li}^{(0)} + \sum_{k=1}^{K}w(k,K)\hat \Delta_{li}^{(k)}
\end{align}
for $l=1, 2, 5$, and $6$, with
 \begin{align*}
        &\hat \Delta_{1i}^{(k)} = \frac{1}{T-k-2}\sum_{t=k+3}^T \big(W_{it}W_{it}^{\prime}-\hat \Pi_{i,W^2}\big)\hat D^\prime e_b^\prime\hat \Gamma_i^{-1}Z_{i,t-1-k} \cdot e_l^\prime \hat U_{i,t-k-1},\\
         &\hat \Delta_{2i}^{(k)} =\frac{1}{T-k-2}\sum_{t=k+3}^T e_b^\prime \hat \Gamma_i^{-1} (\hat \Gamma_{i} - Z_{it}Z_{it}^\prime)\hat \Gamma_i^{-1} Z_{i,t-k-1} \cdot e_l^\prime \hat U_{i,t-k-1},\\
         &\hat \Delta_{5i}^{(k)} =\frac{1}{T-k-2}\sum_{t=k+3}^T (W_{it} -\hat \Pi_{i,W}) e_c^\prime\hat\Gamma_i^{-1} Z_{i,t-k-1}\cdot \hat U_{i,t-k-1}^\prime,\\
          &\hat \Delta_{6i}^{(k)} =\frac{1}{T-k-2}\sum_{t=k+3}^T e_c^\prime\hat\Gamma_i^{-1} (\hat\Gamma_{i} - Z_{it}Z_{it}^\prime)\hat\Gamma_i^{-1}Z_{i,t-k-1}\cdot \hat U_{i,t-k-1}^\prime,
    \end{align*}
for $k = 0,\dots,K$. Here,
 \begin{align} \label{eq: def hat Uit}
 \begin{split}
&\hat U_{it} = Y_{it} - (Z_{it}^\prime\otimes I_m)\hat{\beta}_i,\,\,\,\,\,\,\,\,\,\,\,\,\,\,\,\,\hat \Pi_{i,W^2} = \frac{1}{T-1}\sum_{t=2}^TW_{it}W_{it}^\prime,\\
&\hat \Gamma_i = \frac{1}{T-1}\sum_{t=2}^T Z_{it}Z_{it}^\prime,\,\,\,\,\,\,\,\,\,\,\,\,\,\,\,\,\,\,\,\,\,\,\,\hat{\Pi}_{i,W} = \frac{1}{T-1}\sum_{t=2}^TW_{it},
\end{split}
\end{align}
and we follow \cite{newey1986simple} to choose
    \begin{align*}   %\label{eq: HAC weight, window}
        w(k,K) = 1-\frac{k}{K+1}\,\,\mbox{ and }\,\,K = \lfloor3 \times T^{1/5}\rfloor.
    \end{align*}

For $\Delta_{3}$, $\Delta_{4}$, and $\Delta_{7}$, their estimators are formed using the following plug-in method:
    \begin{align*}
        &\hat \Delta_{3} = -\frac{1}{N}\sum_{i=1}^N \hat \Pi_{i,W^2} \hat D^\prime \hat \sigma_{b_i}^2, \\
         &\hat \Delta_4 = -\frac{1}{N(T-1)}\sum_{i=1}^N\sum_{t=2}^T\hat \Pi_{i,W} e_b^\prime\hat \Gamma_i^{-1} Z_{it} e_l^\prime \hat U_{it}\cdot e_c^\prime \hat \Gamma_i^{-1} Z_{it} \hat U_{it}^\prime,\\
         &\hat \Delta_7 = \frac{1}{N(T-1)}\sum_{i=1}^N\sum_{t=2}^Te_b^\prime \hat \Gamma_i^{-1}Z_{it}\cdot e_l^\prime \hat U_{it}\cdot W_{it}\hat U_{it}^\prime,
     \end{align*}
     where
     \begin{align}\label{eq: def hat sigma bi}
         &\hat \sigma_{b_i}^2 =  S_b \left(\frac{1}{T-1}\sum_{t=2}^T \hat \Gamma_i^{-1} Z_{it}Z_{it}^\prime\hat \Gamma_i^{-1}  \otimes \hat U_{it} \hat U_{it}^\prime\right) S_b^{\prime}.
     \end{align}

\vspace{2mm}

%% if your bibliography is in bibtex format, uncomment commands:
\bibliographystyle{imsart-nameyear} % Style BST file (imsart-number.bst or imsart-nameyear.bst)
\bibliography{test}       % Bibliography file (usually '*.bib')

%% or include bibliography directly:
% \begin{thebibliography}{}
% \bibitem{b1}
% \end{thebibliography}

\end{document}